%% file: main.tex
\documentclass{article}
\usepackage[T1]{fontenc}
\usepackage[table]{xcolor}
\usepackage{iclr2027_conference,times}
\usepackage{amsmath,amssymb,graphicx,booktabs,multirow}
\usepackage{url,algorithm,algpseudocode,longtable,fancyvrb}
\usepackage{placeins,wrapfig,needspace}
\usepackage{array}
\usepackage{hyperref}
\hypersetup{hidelinks}
\usepackage{float}
\newcommand{\method}{MemVista}

\input{numbers}

\title{MemVista: Domain-Adaptive User Memory Evolution for LLM Recommendation Agents}
\author{Ziyi Ni\textsuperscript{1,2,*,\ensuremath{\dagger}}\quad
  Wangzi Yao\textsuperscript{1,*}\quad
  Zhiyu Pan\textsuperscript{2}\quad
  Zhiwei Fang\textsuperscript{2}\quad
  Changping Peng\textsuperscript{2}\quad
  Ching Law\textsuperscript{2}\\[6pt]
  \normalfont\textsuperscript{1} Institute of Automation, Chinese Academy of Sciences\\
  \normalfont\textsuperscript{2} JD.com
}
\date{}
\hypersetup{
  pdftitle={MemVista: Domain-Adaptive User Memory Evolution for LLM Recommendation Agents},
  pdfauthor={Ziyi Ni, Wangzi Yao, Zhiwei Fang, Changping Peng, Ching Law}
}
\iclrpreprintcopy
\begin{document}
\raggedbottom
\maketitle
\begingroup
\renewcommand{\thefootnote}{\fnsymbol{footnote}}
\footnotetext[1]{\enspace Equal contribution.}
\footnotetext[2]{\enspace Corresponding author.}
\endgroup
\begin{abstract}
\input{abstract}

\end{abstract}
\input{introduction}

\input{related_work}
\input{method}
\input{experiments}
\input{discussion}

\label{end:body}
\section*{Reproducibility statement}
Appendices~\ref{app:protocol}--\ref{app:stats} specify data processing,
memory construction, selection rules, complete prompt templates, and statistical
analysis. Available domain results, integer counts, paired intervals, and individual-run summaries accompany the repeated controls. GLM Fixed domain-prior facets and GEPA are reported as aggregate means. Appendix~\ref{app:sets} gives facet examples condensed from proposal rationales. Appendix~\ref{app:supplementary} reports additional evaluation and robustness analyses.

\section*{AI use statement}
Generative AI tools assisted with language polishing, figure presentation, and the interpretation and presentation of reported experimental results. All AI-assisted content was reviewed by the authors, who take full responsibility for the final text, claims, and scientific content.

\bibliography{refs}
\bibliographystyle{iclr2027_conference}
\clearpage
\appendix
\input{appendix}
\end{document}

%% file: numbers.tex
\newcommand{\ExtractionCI}{0.1, 1.9}
\newcommand{\RowRange}{15.8}

\newcommand{\PriorGain}{10.3}
\newcommand{\FreshGain}{3.2}
\newcommand{\ShuffledGain}{5.8}
\newcommand{\PooledGain}{4.4}
\newcommand{\PolicyMemoryGain}{6.8}
\newcommand{\PolicyMemoryCI}{5.9, 7.7}
\newcommand{\MarsTransferGain}{11.8}
\newcommand{\MarsTransferCI}{11.0, 12.6}
\newcommand{\DirectTransferGain}{12.3}
\newcommand{\DirectTransferCI}{11.5, 13.1}

\newcommand{\YelpDifference}{23.0}
\newcommand{\BabyDifference}{16.0}

\newcommand{\HistoryGain}{10.7}
\newcommand{\MaskedGain}{9.0}

\newcommand{\StrongAuditCI}{0.7, 2.5}

%% file: abstract.tex
When a compact user memory discards useful history, improving the downstream
recommendation policy cannot directly recover that evidence. We study whether
memory facets, instructions about which historical distinctions to retain,
are a useful target of recommendation learning. \textbf{Which historical distinctions are worth preserving depends
on the domain}, even after matching profile token budget and the total size of
banks of domain-specific facets. We introduce \method{} to \textbf{learn memory
facets automatically from recommendation errors}. Facets configure
evidence extraction and profile synthesis, while the recommendation prompt
remains fixed and never receives them. Evaluation covers twelve domains and
six backbones. With GLM, MemVista outperforms Facets from pooled errors
by \PooledGain{} percentage points and Shuffled facets with matched total storage
by \ShuffledGain{} points. Target-aware diagnosis improves over Adaptive facets w/o correctness by \HistoryGain{} percentage points and Adaptive facets w/o target by
\MaskedGain{} points. Frozen facets also improve direct summarization and an
existing hierarchical memory manager without further search. A blinded, length-controlled exchange with strong reference
memories directly tests the value of the additional retained evidence. Together, these results establish the empirical value
of supervised content selection beyond domain priors, memory architecture,
and ranking-policy adaptation.

%% file: introduction.tex
\section{Introduction}

Recommending the next item is a bet on which part of a user's past still matters. A decade of progress has widened what recommenders can read: interaction patterns \citep{rendle2009bpr,kang2018sasrec,he2020lightgcn}, language and item semantics \citep{geng2022p5,bao2023tallrec,zhang2023instructrec,hou2023rankers}, and agent-gathered evidence \citep{wang2023recmind,huang2023interecagent}. Yet the deciding user representation remains bounded: more state raises serving cost, and even full histories can be underused by LLM recommenders \citep{lin2023rella}. As reading capacity grows, the constraint therefore shifts inward: not whether evidence exists, but which user distinctions are worth preserving in the small representation the ranker sees.

The compact user state need not be a single memory object. We use two compressions---behavior into decision-relevant preferences, then a profile---so memory can evolve both what facets it retains and how it distills them for ranking. 
Existing work focuses largely on organizing and maintaining this state: MemRec derives curation rules from domain statistics \citep{chen2026memrec}, while AtomRec links atomic memories into evidence paths \citep{hu2026atomrec}; related methods update per-user knowledge through reflection and feedback \citep{zhang2023agentcf,xu2025iagent,tao2026sager}. Yet across these approaches, what memory retains is still largely fixed in advance by predefined taxonomies, structures, or templates. The harder question lies upstream: which distinctions are worth remembering at all? Domain descriptions alone cannot reveal such distinctions: two diners may prefer the same restaurant chain yet live at different distances from it; two readers may share a genre yet differ in reading progress.

\begin{wrapfigure}{R}{0.50\textwidth}
\vspace{-\intextsep}
\centering
\includegraphics[width=\linewidth]{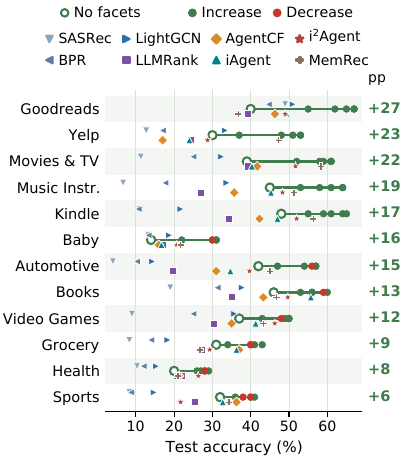}
\caption{Facet evolution in one GLM-5.2 run. Revisions are accepted based
on validation accuracy; the plotted checkpoints show test accuracy.
Open circles denote the No facets starting point, and green and red dots
mark increases and decreases in test accuracy, respectively. Other
markers denote baseline recommenders. Right: final minus initial test
accuracy, in percentage points.}
\label{fig:evolution}
\end{wrapfigure}

\textbf{Which historical information should a compact memory preserve for a particular domain?} Domain knowledge provides a starting point, as MemRec's curation rules illustrate \citep{chen2026memrec}. Recommendation errors then reveal where these priors fall short: contrasting the prediction with the observed next item can expose history-supported distinctions missing from memory. Domain priors provide the start; error--choice contrasts drive revision.

We therefore make memory content---not memory machinery---the learnable object. \method{} learns a domain-shared set of \emph{facets}: natural-language specifications of which historical distinctions to extract and retain. 
\textbf{To our knowledge, MemVista is the first framework to evolve
domain-shared memory facets from next-item recommendation errors.}
Facets guide both extraction and synthesis: which evidence is found and which survives compression. MemVista diagnoses training errors, revises facets, rebuilds profiles, and accepts validation improvements. New profiles change the errors examined next. Facets are shared across a domain and frozen before testing. Test profiles use only history, without candidates, and the ranking prompt stays fixed.

Evolution also produces reusable domain knowledge: facets specify series progression, compatibility supported by prior purchases, and changes in care needs supported by chronological evidence. Cross-domain substitutions and transfer to other constructors test where these priorities remain useful.

Experiments across twelve domains and six language-model backbones examine both
recommendation performance and the information learned through evolution.
Our contributions are threefold.
\begin{itemize}
\item \textbf{Domain-dependent information for recommendation.} We show that
the usefulness of memory facets depends on the recommendation domain.
At matched budgets, domain grouping improves GLM accuracy over pooled errors by
4.4 percentage points and randomly mixed groups by 5.8
points; cross-domain substitutions reveal both specialization and reuse.
\item \textbf{Memory evolution guided by recommendation errors.} To our
knowledge, we are the first to evolve domain-shared memory facets from next-item
recommendation errors and use them in both extraction and synthesis.
Labeled diagnosis improves GLM accuracy over target-masked adaptation by
9.0 points, and continued revision improves over independent proposals
informed by errors by 3.2 points. Corresponding GPT-5 controls support
both effects.
\item \textbf{Reusable domain facets and evidence of their value.} We give domain facet examples and show that the learned sets improve direct summarization and a
hierarchical memory manager without further search. Controlled fact exchange
shows that additional historical facts retained by these facets help
recommendation, connecting the learned domain priorities to useful user evidence.
\end{itemize}

%% file: related_work.tex
\section{Related Work}
\paragraph{User Representation for Recommendation.}
BPR, SASRec, and LightGCN represent users through pairwise preferences, sequential dynamics, and collaborative structure \citep{rendle2009bpr,kang2018sasrec,he2020lightgcn}. P5 and TALLRec enrich representations through language generation or instruction tuning \citep{geng2022p5,bao2023tallrec}, while KAR, RLMRec, and LLaRA incorporate external knowledge or align semantic and collaborative representations \citep{xi2023kar,ren2023rlmrec,liao2023llara}. These approaches improve preference encoding while leaving the choice of domain-specific facets implicit. We learn these facets to guide persistent user memory.

\paragraph{Evidence for Recommendation Decisions.}
LLM recommenders draw on item semantics and review-derived cues \citep{lyu2024llm,na2024enhancing}, selected demonstrations and sequential transition patterns \citep{wang2024whole,zhai2025learning}, preference strength and recency \citep{ouyang2026makes}, and multiple preference signals or recommender tools \citep{kim2026ucgrec,huang2023interecagent}. These approaches enrich evidence along largely predefined dimensions. We use prediction errors to refine which dimensions matter.

\paragraph{Evolving Recommendation Memory.}
Recommendation agents increasingly update user knowledge through interaction and feedback, from reflected user--item memories and dynamic profiles to structured memory graphs and hierarchical lifecycles \citep{zhang2023agentcf,xu2025iagent,chen2026memrec,shen2026mars,hu2026atomrec}. SAGER further evolves per-user reasoning policies rather than memory content alone \citep{tao2026sager}. These approaches largely retain predefined preference schemas or adapt decision principles per user. We pool feedback across users to evolve domain-level facets that guide future profile construction.

\paragraph{General Agent Self-Evolution.}
Agent memory has progressed from retaining and reorganizing experience 
\citep{park2023generative,zhong2023memorybank,packer2023memgpt,chhikara2025mem0,xu2025amem} to improving how agents learn from experience itself. Reflexion distills feedback into reusable verbal lessons \citep{shinn2023reflexion}; GEPA evolves prompts through trajectory-level reflection \citep{agrawal2025gepa}; MemEvolve jointly adapts experiential knowledge and memory architectures \citep{zhang2025memevolve}; and MemSkill learns and expands reusable memory skills from hard cases \citep{zhang2026memskill}. We bring feedback-driven self-evolution to recommendation, learning what evidence to seek across users in a domain.

%% file: method.tex
\section{Method}
\label{sec:method}

\begin{figure}[!htbp]
\centering
	\includegraphics[width=0.49\linewidth]{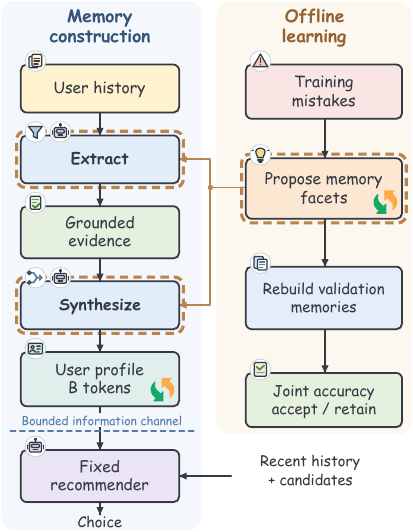}
	\caption{Facets guide extraction and synthesis. Training errors drive revisions; rebuilt validation profiles determine acceptance. Only user facts reach the fixed recommender.}
	\label{fig:arch}
\end{figure}

MemVista learns domain-shared facets from training errors and selects them by validation accuracy, with the memory procedure, model weights, and ranking prompt fixed (Figure~\ref{fig:arch}).

\subsection{Memory Facets and Inputs}

Each item carries its available metadata. For user $u$ with $t$ interactions
before prediction, the chronological history is $H_{u}=(x_{u}^{1},\ldots,x_{u}^{t}
)$, where $x_u^j$ is the item in the $j$th recorded interaction ($j=1,\ldots,t$). The candidate set is $C_{u}$, and $x_{u}^{+}\in C_{u}$ is the observed next item.
The recent window $W_{u}$ keeps the last $L$ interactions, or the whole history if
shorter; the profile $s_{u}$ stores user facts within a token budget $B$.

A facet is a natural-language specification of what to extract and retain. Each domain
$d$ shares one facet set $\mathcal{P}_{d}$ across its users. With
$\operatorname{Build}$ the profile constructor, $\operatorname{Rec}$ the fixed recommender,
and $\hat x_{u}$ the predicted next item,

\begin{equation}
	\begin{aligned}
		s_{u}      & =\operatorname{Build}(H_{u};\mathcal{P}_{d}), \\
		\hat x_{u} & =\operatorname{Rec}(s_{u},W_{u},C_{u}),
	\end{aligned}
	\label{eq:route}
\end{equation}

\noindent
where the semicolon separates user input from the shared facet set.

The constructor receives history and facets but no candidates; the recommender
receives the profile, recent window, and candidates but no facet text, identifiers,
or domain policy. History beyond the window reaches the recommender only through the profile.

\subsection{Building User Profiles}

We fix the memory architecture and build each profile with two model calls sharing
one facet set: $\operatorname{Extract}$ identifies evidence and temporal
relations across the full history, yielding the evidence set $E_{u}$;
$\operatorname{Synthesize}$ selects and compresses evidence into user facts,

\begin{equation}
	\begin{aligned}
		E_{u} & =\operatorname{Extract}(H_{u};\mathcal{P}_{d}),                                        \\
		s_{u} & =\operatorname{Synthesize}(E_{u};\mathcal{P}_{d}), \qquad |s_{u}|_{\mathrm{tok}}\le B,
	\end{aligned}
	\label{eq:construct}
\end{equation}

\noindent
where $|s_{u}|_{\mathrm{tok}}$ is the profile length in tokens.

Each entry in $E_{u}$ pairs a history-supported statement with its history indices
and uncertainty. A facet about a series, for example, leads the constructor to
record which installments appear in the history, without instructing the recommender
to choose a sequel.

Here $\varnothing$ denotes the empty set. When $\mathcal{P}_{d}=\varnothing$, both calls fall back to generic prompts
prioritizing stable preferences, recurring patterns, current needs, and supported
constraints. 
With or without facets, all output statements must be supported by the user's
interaction history. Appendix~\ref{app:content-audit} describes how we audit this support. 

The constructor has no learned editor, scheduler, or retrieval policy. Section~\ref{sec:builders} transfers frozen facets to direct summarization and a hierarchical memory manager. The default task builds a profile from all history available at a prediction point.

\subsection{Learning from Recommendation Errors}

Each domain has its own training, validation, and test cases, starting from
$\mathcal{P}_{d}=\varnothing$ and repeating four steps per round.

\paragraph{1. Diagnose errors.}
The reflector examines selected training errors---each case's history, current
profile, candidates, prediction, and observed next item---and identifies history-supported
information that is missing or unclear in the profile.

\paragraph{2. Propose a revision.}
The proposer revises the current facet set from these diagnoses, merging duplicates;
each proposal is a complete set meeting the count limit $K$ and a whole-set
token limit.

\paragraph{3. Validate the proposal.}
Validation profiles are rebuilt from their original histories with the proposed set,
then scored by the fixed recommender. Writing $i=1,\ldots,n_{d}$ for domain $d$'s
validation cases, $W_{i}$, $C_{i}$, and $x_{i}^{+}$ are each case's recent
window, candidate set, and observed next item.

Writing $\mathcal{P}$ for the set under evaluation---current or proposed---and
$s_{i}(\mathcal{P})$ for case $i$'s rebuilt profile, validation accuracy in domain
$d$ is given below. The indicator $\mathbf{1}[\cdot]$ equals 1 when its condition is true and 0 otherwise:

\begin{equation}
	A_{d}(\mathcal{P})=\frac{1}{n_{d}}\sum_{i=1}^{n_d}\mathbf{1}\!\left[ \operatorname{Rec}
	\bigl(s_{i}(\mathcal{P}),W_{i},C_{i}\bigr)=x_{i}^{+} \right]. \label{eq:validation}
\end{equation}

\paragraph{4. Update or retain the set.}
A proposal is accepted only if it strictly improves validation accuracy. Acceptance
rebuilds training profiles and refreshes cached predictions before the next errors
are collected; rejection retains the current set and cache.

The reflector reads aggregate validation accuracy but never validation histories,
individual errors, or labels. Each validation scores the complete facet set, and
selection does not use recommendation reasons to score individual facets.

Each domain allows at most $G$ proposal evaluations, stops early only when no training
errors remain, and uses the same settings; after training, its facet set is
frozen and never updated by test outcomes. Appendix~\ref{app:algorithm} gives the
full procedure.

%% file: experiments.tex
\section{Experiments}
\label{sec:exp}
The evaluation separates the value of the complete system from the learning
object, its domain dependence, and its relation to ranking policy.

\subsection{Setup}
We use Goodreads, Yelp, and ten Amazon Reviews 2023 categories
\citep{wan2018goodreads,hou2024amazon,yelp2024data}. Each domain has 300 training, 300 validation, and 300 test cases, with disjoint users across splits. A case pairs a pre-target history with ten candidates---the observed next item and nine uniformly sampled unseen items from the same domain---shuffled once per case and shared by all methods. The metric is candidate-selection accuracy. Macro accuracy weights the twelve domains equally. This task measures reranking within a fixed candidate set, not full-catalog retrieval.
Unlike instruction-conditioned recommendation on InstructRec
\citep{xu2025iagent}, the input contains no request generated from the
held-out item's review. Every method predicts the next interaction from
the history and candidate metadata.

We compare SASRec \citep{kang2018sasrec}, BPR \citep{rendle2009bpr},
LightGCN \citep{he2020lightgcn}, LLMRank \citep{hou2023rankers},
AgentCF \citep{zhang2023agentcf}, iAgent and i$^2$Agent \citep{xu2025iagent},
and MemRec \citep{chen2026memrec}. Language-based baselines receive the same available item metadata and pre-target histories while preserving their own memory and retrieval procedures, and the constructor study additionally uses our reimplementation of MARS \citep{shen2026mars}.
The main comparison evaluates the full framework on six backbones: four open-weight models---DeepSeek-V4-Pro \citep{deepseek2026v4}, Kimi K3 \citep{moonshot2026kimik3}, Qwen3.8-Max (2.4T) \citep{qwen2026qwen38}, and GLM-5.2 \citep{glm2026glm5}---and two proprietary models, GPT-5 \citep{openai2025gpt5} and GPT-5.6 Terra \citep{openai2026gpt56}.
For each run, the same backbone is used across all LLM-based components, with facets learned independently for each backbone. Terra evaluates only the three leading memory methods; subsequent analyses use GLM-5.2 unless stated otherwise. GPT-5 repeats the key content-learning controls (Table~\ref{tab:gpt-controls}). 

The constructor uses a five-item recent window, at most fifty historical interactions, a 256-token profile, and at most twelve facets within 768 tokens; evolution performs twelve candidate-validation opportunities and accepts only strictly positive validation improvements. 
Fixed domain-prior facets is reported as an aggregate accuracy in Table~\ref{tab:content}. The other rows average three complete construction-and-selection runs on the same test users. Tables~\ref{tab:control-intervals}, \ref{tab:content-domains}, and~\ref{tab:all-runs} provide the available paired intervals, domain results, and individual runs. GEPA is reported separately as an aggregate mean in Table~\ref{tab:optimizer}.
Repeated analyses report paired user-bootstrap 95\% intervals over 10,000 resamples, preserving each user's three-run cluster; these capture test-sample variation conditional on the runs, with run-level differences reported separately. Data processing, baseline fitting, templates, and exact selection rules are in Appendix~\ref{app:protocol}.

\subsection{Overall Recommendation Performance}
\input{table_overall}

Table~\ref{tab:overall} reports per-domain and macro accuracy, averaging four prediction repetitions of each frozen system; the controlled studies below use separate three-run batches (Appendix~\ref{app:protocol}).

\method{} achieves the highest macro accuracy on all six backbones, exceeding each backbone's strongest baseline by 5.2--10.3 points, and is best or tied best in 68 of 72 backbone--domain settings. The largest gain occurs with GLM-5.2: 0.510 vs. 0.407 for MemRec (+10.3 points). Appendix~\ref{app:protocol} explains task adaptation and domain variation.

\subsection{Learning the Content of a Bounded Memory}
\label{sec:content-controls}
Table~\ref{tab:content} reports seven controls with the constructor, recent
window, profile token budget, facet set token budget, final ranker, and evaluation
cases held fixed. Appendix~\ref{app:control-definitions} defines the controls
and Appendix~\ref{app:control-protocols} details their protocols.
GPT-5 closely reproduces the GLM-5.2 pattern in Table~\ref{tab:gpt-controls}.

\begin{figure}[!tbp]
\centering
\begin{minipage}[t]{0.49\linewidth}
\centering\includegraphics[width=\linewidth]{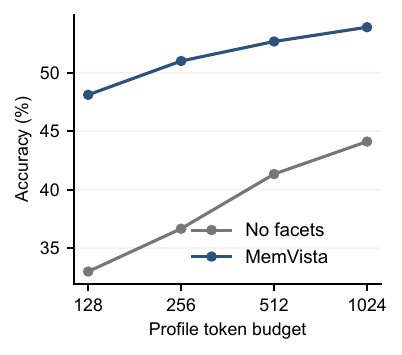}
\caption{Accuracy under different profile token budgets. Facets learned at
256 tokens are reused unchanged.}
\label{fig:capacity}
\end{minipage}\hfill
\begin{minipage}[t]{0.49\linewidth}
\centering\includegraphics[width=\linewidth]{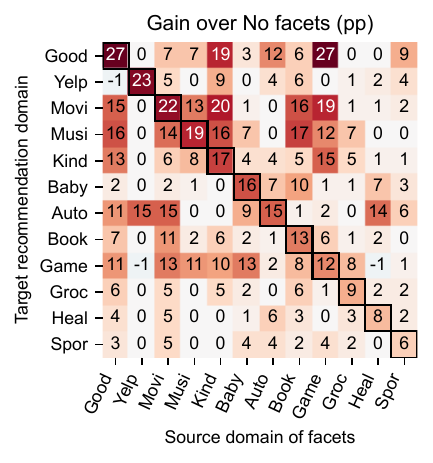}
\caption{Cross-domain substitution gains over each row's No facets baseline (pp, rounded). Rows: target domains; columns: facet sources. Outlines mark matched sets.}
\label{fig:transfer}
\end{minipage}
\end{figure}

\input{table_content}

\textbf{Domain priors alone leave substantial room for improvement.}
The Fixed domain-prior facets control reaches 0.407 compared with 0.367 for No facets,
leaving a descriptive \PriorGain{}-point gap to \method{}. Knowing the domain and selecting
a plausible facet set therefore does not recover the benefit of learning from
recommendation errors. Selection uses validation labels in all searches.

\textbf{Target-aware diagnosis adds value beyond masked training cases.}
Adaptive facets w/o correctness reaches 0.403, and the full procedure adds
\HistoryGain{} points. Adaptive facets w/o target reaches 0.420, leaving a
\MaskedGain{}-point difference. The latter replays the full method's selected case identifiers but rebuilds profiles under its own facets. Both controls hide targets, correctness flags, and labeled diagnoses. The comparison therefore tests target-aware diagnosis across separate memory-learning trajectories with matched case identifiers.

\textbf{Iterative revision versus independent proposals.}
Independent facet proposals constructs a fresh facet set at each round without inheriting the incumbent set or its scores. It achieves 0.478 macro accuracy, 7.1 points above Fixed domain-prior facets and \FreshGain{} points below \method{}. Both methods have twelve proposal opportunities and inspect up to 48 sampled error records per domain. The comparison evaluates iterative facet revision and error-pool refresh jointly.

\textbf{Facet learning with GEPA.}
We also learn facets with GEPA~\citep{agrawal2025gepa}, using the same facet representation, constructor, and ranker. Each method is allowed up to twelve full candidate validations. GEPA achieves an aggregate macro accuracy of 0.483, compared with 0.510 for \method{} (Table~\ref{tab:optimizer}); both outperform No facets.
For GEPA, we report the aggregate mean.

\textbf{Facet gains across profile budgets.}
We vary the profile budget from 128 to 1,024 tokens, reusing the facets learned at 256 tokens without further search (Figure~\ref{fig:capacity}).
Facet-guided profiles outperform No facets at every tested budget.
At 256 tokens, MemVista achieves 51.0\% accuracy, compared with 44.1\% for No facets at 1,024 tokens. With the same ranking prompt, providing the full available history (up to 50 records) yields 47.8\%, while selecting historical records by similarity to the candidates under the
same 256-token budget yields 47.1\% (Table~\ref{tab:all-runs}).

\textbf{Evolution dynamics.}
The controls above compare final facet sets. Figure~\ref{fig:evolution}
instead follows recommendation accuracy while each domain's set evolves:
every domain improves over the No-facets starting point, with net gains
between 6 and 27 points (27 on Goodreads, 23 on Yelp, and 22 on Movies \&
TV), and accepted revisions occasionally reduce test accuracy (red dots), because acceptance uses validation accuracy.
Appendix~\ref{app:evolution} traces error composition, facet-space
trajectories, per-category yield, and the semantic composition of learned
facets on the same runs.

\subsection{Domain Dependence and Transfer}
Table~\ref{tab:content} compares grouping errors by domain with pooling them
across domains or learning from randomly mixed groups. The Facets from pooled errors control reaches
0.466, below MemVista by \PooledGain{} points. Its shared set has the same
limits of twelve facets and 768 tokens per builder invocation. Each of its
twelve joint validations evaluates all domains, matching the total
number of domain validations in twelve separate searches.

The Shuffled facets control additionally matches total facet storage, per-call token budget,
training records, and evaluation budget. It reaches 0.452, a gap of
\ShuffledGain{} points. Grouping by the target domain therefore helps beyond
merely maintaining twelve independently optimized sets.

In Figure~\ref{fig:transfer}, cell $(i,j)$ builds profiles from target domain $i$'s histories with facets learned in source domain $j$. Only the source set changes within a row; there is no adaptation, and facets never enter the ranker. The diagonal uses each domain's own facets. Gains subtract the row's No facets accuracy. All cells and baselines use one evaluation pass, separate from the repeated controls (Appendix~\ref{app:stats}).

The mean within-row range is \RowRange{} points.
On Yelp, its own set outperforms Baby's set by \YelpDifference{} points.
On Baby, its own set outperforms Yelp's by \BabyDifference{} points.
This reversal, selected after inspecting the complete matrix, supports target-dependent usefulness. Transfer also remains substantial: Games facets are competitive on Goodreads, and Yelp and Movies \& TV facets transfer to Automotive. Domain adaptation matches evidence priorities without requiring semantic isolation.

\subsection{Reusing Facets across Constructors}
\label{sec:builders}
\input{table_builders}

Table~\ref{tab:builders} transfers frozen Fixed domain-prior and MemVista facets from the default constructor. Direct summarization compresses the full history in one call; MARS retains its hierarchy and retrospective schedule. Facets enter only memory construction, with no further search or validation selection.

Learned facets improve direct summaries from 0.376 to 0.499 (\DirectTransferGain{} points, $[\DirectTransferCI]$) and MARS from 0.408 to 0.526 (\MarsTransferGain{} points, $[\MarsTransferCI]$); native MARS reaches 0.382. These gains support reuse beyond the default constructor, with MARS plus learned facets the strongest combined system.

\subsection{Direct Evidence of Information Preservation}
\input{table_strong_audit}

Table~\ref{tab:audit-strong} tests the additional facts relative to strong
references, rather than only No facets. We preselect fifty users per domain
by identifier hash and use run 2. Annotators see histories and anonymized profiles,
without candidates, targets, predictions, or method identities. They identify
supported assertions and normalize their wording. Appendix~\ref{app:content-audit}
details factual support, normalization, and the exchange protocol.

For each reference, match its canonical factual payload with the learned payload
in fact count and token length within two tokens. Exchange only supported
learned-only facts whose entire evidence precedes the recent five-item window.
The choice of facts remains blind to labels. There are 250 eligible exchanges for Adaptive facets w/o correctness,
230 for Adaptive facets w/o target, and 218 for Independent facet proposals. Other users retain unchanged
inputs, and all 600 remain in each denominator.

Inserting these facts improves the three references by 1.8, 1.7, and 1.5 points,
respectively. Table~\ref{tab:audit-rendering} reports the original and canonical
accuracies on these same users. Canonicalization changes each reference by
0.3 points. MemVista changes from 0.525 to 0.502 because canonicalization also matches factual subsets and length; the exchange comparison uses these matched canonical profiles.
In the Adaptive facets w/o correctness comparison, the learned canonical profile
scores 0.502. Replacing its selected facts with reference facts reduces accuracy
to 0.480, while replacing equally old, length-matched control facts yields 0.495.
The difference between those replacement effects has interval $[\StrongAuditCI]$.
Exchanging at most two older facts per eligible user thus establishes the usefulness of retained evidence. 
Appendix~\ref{app:strong-audit} specifies all directions and matching rules.

\subsection{Ablation and Separation from Ranking Policy}
\input{table_factorial}
\textbf{Memory learning complements better reasoning instructions.}
Table~\ref{tab:factorial} crosses No facets and MemVista with fixed and learned
ranking policies. The ranking policy is learned independently using profiles built without facets, the same training cases, and twelve validation opportunities.
It is then frozen and reused in both rows. Combining the learned components
requires no further search. Learned memory improves accuracy under this stronger
ranker by \PolicyMemoryGain{} points with interval $[\PolicyMemoryCI]$.
The memory benefit persists, although the 6.8-point gain is smaller than the fixed ranker's 14.3 points, indicating overlapping benefits.

\textbf{The primary effect enters through extraction.}
With the learned set held fixed, applying it only in extraction achieves 0.500,
while synthesis-only use achieves 0.427. The full configuration achieves 0.510
and No facets 0.367. The full-minus-extraction difference is 1.0 point,
with interval $[\ExtractionCI]$. We treat the large extraction gain as the main
placement result and the smaller synthesis increment as a refinement.
Table~\ref{tab:placement} gives the full comparison in the appendix.

\textbf{Harder candidate selection.}
We freeze every learned facet set and form a 50-candidate diagnostic using
semantically similar negatives. MemVista reaches 0.329, compared with 0.310 for
Independent facet proposals, 0.298 for Facets from pooled errors, and 0.270 for MemRec.
The task is constructed from target-neighbor items and is not a retrieval benchmark.
Table~\ref{tab:hard} and Appendix~\ref{app:hard} give the full protocol.

%% file: table_overall.tex
\input{table_full}

%% file: table_full.tex
\begin{table}[!t]
\centering
\footnotesize
\setlength{\tabcolsep}{1.6pt}
\renewcommand{\arraystretch}{1}
\caption{Accuracy across twelve domains and six LLM backbones. The first three rows report shared traditional recommenders that do not use an LLM. Mean is the macro average across domains. Bold and underlining indicate the best and second-best results within each LLM group, respectively.}
\resizebox{\linewidth}{!}{\begin{tabular}{lcccccccccccccc}
\toprule
Method & Model & Goodr. & Yelp & M\&TV & Music & Kindle & Baby & Auto & Books & Games & Groc. & Health & Sports & Mean \\
\midrule
SASRec & \multirow{3}{*}{\textit{N/A}} & 0.490 & 0.127 & 0.113 & 0.067 & 0.110 & 0.133 & 0.040 & 0.190 & 0.090 & 0.083 & 0.103 & 0.083 & 0.136 \\
BPR &  & 0.447 & 0.170 & 0.250 & 0.177 & 0.107 & 0.133 & 0.103 & 0.313 & 0.250 & 0.140 & 0.120 & 0.087 & 0.191 \\
LightGCN &  & 0.510 & 0.333 & 0.323 & 0.337 & 0.217 & 0.187 & 0.143 & 0.377 & 0.357 & 0.183 & 0.153 & 0.147 & 0.272 \\
\midrule
LLMRank &  & 0.280 & 0.183 & 0.353 & 0.260 & 0.257 & 0.147 & 0.160 & 0.190 & 0.207 & 0.140 & 0.103 & 0.137 & 0.201 \\
AgentCF &  & 0.197 & 0.150 & 0.377 & 0.180 & 0.167 & 0.107 & 0.240 & 0.297 & 0.170 & 0.197 & 0.093 & 0.133 & 0.192 \\
iAgent &  & \underline{0.487} & 0.237 & 0.553 & 0.373 & 0.483 & 0.150 & 0.247 & \underline{0.517} & 0.343 & 0.240 & 0.173 & 0.253 & 0.338 \\
i$^2$Agent &  & 0.470 & 0.257 & 0.563 & 0.427 & 0.487 & 0.160 & 0.367 & 0.467 & 0.410 & 0.307 & 0.223 & 0.317 & 0.371 \\
MemRec &  & 0.367 & \underline{0.403} & \underline{0.587} & \underline{0.560} & \underline{0.537} & \textbf{0.207} & \underline{0.400} & 0.507 & \underline{0.437} & \underline{0.340} & \underline{0.257} & \underline{0.350} & \underline{0.413} \\
\rowcolor{gray!12}
\textbf{\method{}} & \cellcolor{white}\multirow{-6}{*}{\shortstack[c]{\includegraphics[height=1.4em]{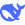}\\[2pt]\textbf{DeepSeek-V4}}} & \textbf{0.610} & \textbf{0.517} & \textbf{0.630} & \textbf{0.583} & \textbf{0.573} & \underline{0.203} & \textbf{0.447} & \textbf{0.523} & \textbf{0.473} & \textbf{0.373} & \textbf{0.283} & \textbf{0.363} & \textbf{0.465} \\
\midrule
LLMRank &  & 0.403 & 0.177 & 0.463 & 0.393 & 0.453 & 0.230 & 0.420 & 0.507 & \underline{0.467} & 0.290 & 0.247 & 0.367 & 0.368 \\
AgentCF &  & \underline{0.530} & 0.200 & 0.550 & 0.383 & \underline{0.560} & 0.193 & 0.350 & 0.490 & 0.410 & 0.290 & 0.280 & \underline{0.370} & 0.384 \\
iAgent &  & 0.500 & 0.293 & 0.580 & 0.500 & 0.520 & 0.213 & 0.380 & 0.560 & 0.400 & \underline{0.343} & \underline{0.283} & 0.360 & 0.411 \\
i$^2$Agent &  & 0.420 & 0.275 & \underline{0.613} & 0.490 & 0.510 & \textbf{0.230} & \underline{0.430} & 0.543 & 0.420 & 0.340 & 0.247 & 0.360 & 0.407 \\
MemRec &  & 0.387 & \underline{0.453} & 0.550 & \underline{0.540} & 0.523 & 0.200 & 0.383 & \underline{0.580} & 0.463 & 0.340 & 0.210 & 0.350 & \underline{0.415} \\
\rowcolor{gray!12}
\textbf{\method{}} & \cellcolor{white}\multirow{-6}{*}{\shortstack[c]{\includegraphics[height=1.4em]{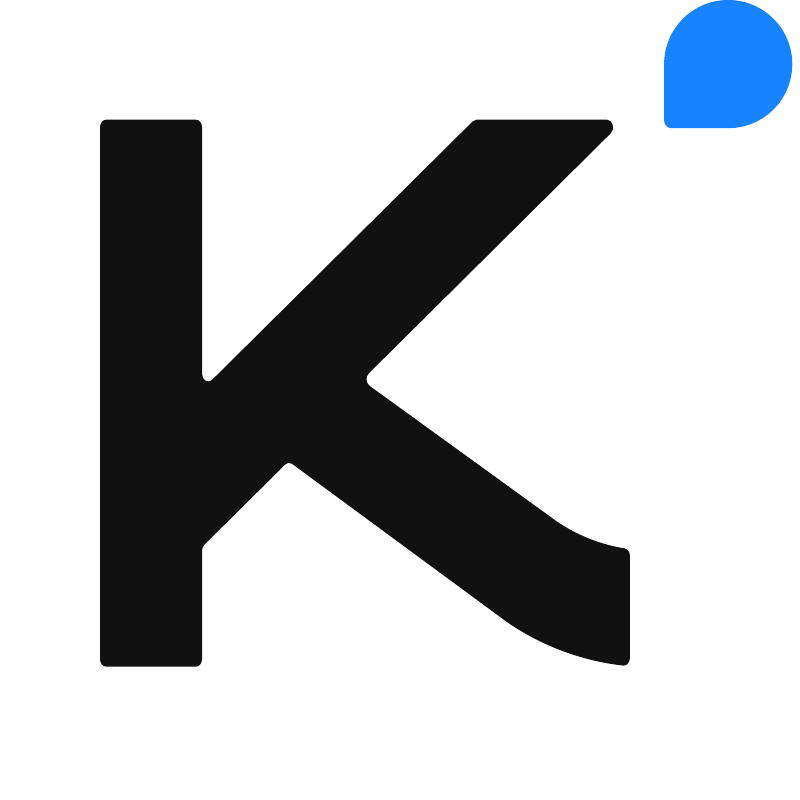}\\[2pt]\textbf{Kimi-K3}}} & \textbf{0.563} & \textbf{0.517} & \textbf{0.653} & \textbf{0.573} & \textbf{0.600} & \underline{0.220} & \textbf{0.453} & \textbf{0.620} & \textbf{0.510} & \textbf{0.370} & \textbf{0.293} & \textbf{0.390} & \textbf{0.480} \\
\midrule
LLMRank &  & 0.420 & 0.270 & 0.460 & 0.363 & 0.463 & 0.207 & 0.263 & 0.393 & 0.410 & 0.217 & 0.140 & 0.310 & 0.326 \\
AgentCF &  & 0.320 & 0.207 & 0.520 & 0.350 & 0.500 & 0.193 & 0.320 & 0.460 & 0.380 & 0.320 & 0.223 & 0.390 & 0.349 \\
iAgent &  & \underline{0.473} & 0.290 & \underline{0.603} & 0.463 & 0.463 & \underline{0.247} & 0.420 & \underline{0.553} & 0.443 & 0.320 & \underline{0.253} & 0.370 & 0.408 \\
i$^2$Agent &  & 0.430 & 0.300 & \textbf{0.620} & \underline{0.490} & \underline{0.530} & 0.237 & \underline{0.463} & 0.540 & \underline{0.480} & \underline{0.333} & 0.223 & \underline{0.410} & \underline{0.421} \\
MemRec &  & 0.367 & \underline{0.493} & 0.523 & 0.463 & 0.480 & 0.193 & 0.337 & 0.493 & 0.410 & 0.240 & 0.167 & 0.343 & 0.376 \\
\rowcolor{gray!12}
\textbf{\method{}} & \cellcolor{white}\multirow{-6}{*}{\shortstack[c]{\includegraphics[height=1.4em]{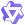}\\[2pt]\textbf{Qwen-3.8}\\\textbf{(2.4T, Max)}}} & \textbf{0.590} & \textbf{0.570} & 0.567 & \textbf{0.603} & \textbf{0.643} & \textbf{0.260} & \textbf{0.530} & \textbf{0.570} & \textbf{0.527} & \textbf{0.403} & \textbf{0.280} & \textbf{0.420} & \textbf{0.497} \\
\midrule
LLMRank &  & 0.393 & 0.243 & 0.393 & 0.270 & 0.343 & 0.170 & 0.197 & 0.350 & 0.303 & 0.273 & 0.220 & 0.253 & 0.284 \\
AgentCF &  & 0.463 & 0.170 & 0.417 & 0.357 & 0.423 & 0.160 & 0.310 & 0.433 & 0.350 & \underline{0.370} & 0.213 & \underline{0.363} & 0.336 \\
iAgent &  & \underline{0.493} & 0.240 & 0.403 & 0.453 & 0.470 & 0.167 & 0.347 & \underline{0.557} & 0.413 & 0.363 & 0.207 & 0.327 & 0.370 \\
i$^2$Agent &  & 0.490 & 0.287 & 0.517 & 0.483 & 0.520 & 0.207 & 0.397 & 0.497 & \underline{0.463} & 0.293 & \underline{0.263} & 0.217 & 0.386 \\
MemRec &  & 0.367 & \underline{0.473} & \underline{0.583} & \underline{0.513} & \underline{0.563} & \underline{0.217} & \underline{0.450} & 0.467 & 0.433 & 0.267 & 0.210 & 0.343 & \underline{0.407} \\
\rowcolor{gray!12}
\textbf{\method{}} & \cellcolor{white}\multirow{-6}{*}{\shortstack[c]{\includegraphics[height=1.4em]{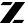}\\[2pt]\textbf{GLM-5.2}}} & \textbf{0.670} & \textbf{0.530} & \textbf{0.607} & \textbf{0.640} & \textbf{0.650} & \textbf{0.307} & \textbf{0.570} & \textbf{0.590} & \textbf{0.490} & \textbf{0.400} & \textbf{0.283} & \textbf{0.383} & \textbf{0.510} \\
\midrule
LLMRank &  & 0.410 & 0.270 & 0.503 & 0.433 & 0.390 & 0.160 & 0.307 & 0.313 & 0.333 & 0.253 & 0.207 & 0.303 & 0.324 \\
AgentCF &  & 0.260 & 0.110 & 0.253 & 0.153 & 0.297 & 0.150 & 0.243 & 0.420 & 0.283 & 0.143 & 0.130 & 0.120 & 0.214 \\
iAgent &  & 0.377 & 0.213 & 0.330 & 0.257 & 0.330 & 0.113 & 0.167 & 0.303 & 0.257 & 0.120 & 0.120 & 0.173 & 0.230 \\
i$^2$Agent &  & \underline{0.450} & 0.287 & \underline{0.557} & 0.427 & 0.523 & 0.177 & 0.327 & 0.497 & 0.420 & 0.240 & 0.203 & 0.293 & 0.367 \\
MemRec &  & 0.423 & \underline{0.520} & 0.490 & \underline{0.610} & \underline{0.593} & \underline{0.203} & \underline{0.467} & \underline{0.553} & \textbf{0.507} & \underline{0.393} & \underline{0.300} & \underline{0.377} & \underline{0.453} \\
\rowcolor{gray!12}
\textbf{\method{}} & \cellcolor{white}\multirow{-6}{*}{\shortstack[c]{\includegraphics[height=1.4em]{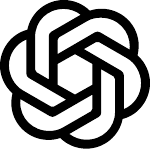}\\[2pt]\textbf{GPT-5}}} & \textbf{0.673} & \textbf{0.627} & \textbf{0.620} & \textbf{0.660} & \textbf{0.667} & \textbf{0.213} & \textbf{0.497} & \textbf{0.623} & \underline{0.470} & \textbf{0.400} & \textbf{0.307} & \textbf{0.433} & \textbf{0.516} \\
\midrule
i$^2$Agent &  & 0.403 & 0.280 & 0.567 & 0.473 & 0.533 & 0.173 & 0.410 & 0.500 & \underline{0.447} & 0.260 & 0.260 & 0.330 & 0.386 \\
MemRec &  & \underline{0.480} & \underline{0.580} & \underline{0.670} & \underline{0.603} & \underline{0.610} & \underline{0.223} & \underline{0.540} & \underline{0.530} & 0.407 & \underline{0.323} & \underline{0.313} & \underline{0.353} & \underline{0.469} \\
\rowcolor{gray!12}
\textbf{\method{}} & \cellcolor{white}\multirow{-3}{*}{\shortstack[c]{\includegraphics[height=1.4em]{openai_logo.pdf}\\[2pt]\textbf{GPT-5.6 Terra}}} & \textbf{0.653} & \textbf{0.607} & \textbf{0.673} & \textbf{0.660} & \textbf{0.643} & \textbf{0.233} & \textbf{0.663} & \textbf{0.620} & \textbf{0.507} & \textbf{0.417} & \textbf{0.313} & \textbf{0.393} & \textbf{0.532} \\
\bottomrule
\end{tabular}
}
\label{tab:overall}
\label{tab:full}
\end{table}

%% file: table_content.tex
\begin{table}[!htbp]
\centering
\begin{minipage}{1\linewidth}
\caption{GLM content-learning controls at fixed token budgets for profiles and facet sets. Each facet-learning run evaluates at most twelve proposed facet sets. Accuracy averages the twelve domains equally. Gap is MemVista's accuracy minus the row's accuracy in percentage points (pp).}
\label{tab:content}
\end{minipage}\par\smallskip
\begin{minipage}{0.60\linewidth}
\centering\small
\setlength{\tabcolsep}{3pt}
\begin{tabular}{@{}p{.62\linewidth}>{\raggedleft\arraybackslash}p{\dimexpr.22\linewidth-6pt\relax}>{\raggedleft\arraybackslash}p{\dimexpr.16\linewidth-6pt\relax}@{}}
\toprule
Facet configuration & Accuracy & Gap \\
\midrule
No facets & 0.367 & 14.3 \\
Fixed domain-prior facets & 0.407 & 10.3 \\
Adaptive facets w/o correctness & 0.403 & 10.7 \\
Adaptive facets w/o target & 0.420 & 9.0 \\
Independent facet proposals & \underline{0.478} & 3.2 \\
Facets from pooled errors & 0.466 & 4.4 \\
Shuffled facets & 0.452 & 5.8 \\
\rowcolor{gray!12}
\textbf{\method{}} & \textbf{0.510} & 0.0 \\
\bottomrule\end{tabular}
\end{minipage}
\end{table}

%% file: table_builders.tex
\begin{table}[!htbp]
\centering
\begin{minipage}{1\linewidth}
\caption{Transfer of frozen facets across memory constructors with GLM.
Prior facets are fixed domain-prior facets; learned facets are MemVista
facets. Both sets are frozen after two-stage selection. Gain is the
accuracy difference between learned and prior facets, in percentage
points. Native MARS retains its original schema and retrospective
configuration.}
\label{tab:builders}
\end{minipage}\par\smallskip
{\small
\setlength{\tabcolsep}{5pt}
\renewcommand{\arraystretch}{1.12}
\begin{tabular}{@{}lrrrr@{}}
\toprule
Constructor & Native & Prior facets & Learned facets & Gain (pp) \\
\midrule
\rowcolor{gray!12}
Two-stage constructor & \underline{0.367} & \underline{0.407} & \underline{0.510} & 10.3 \\
Direct history summary & 0.362 & 0.376 & 0.499 & \textbf{12.3} \\
MARS & \textbf{0.382} & \textbf{0.408} & \textbf{0.526} & \underline{11.8} \\
\bottomrule
\end{tabular}\par
}
\end{table}

%% file: table_strong_audit.tex
\begin{table}[!htbp]
\centering
\caption{Exchanging learned-only older facts into reference profiles.
Gains and paired 95\% intervals use percentage points (pp).
All 600 users remain in the denominator, including no-op exchanges.
Fact count, wording, length, and recent context are controlled.}
\label{tab:audit-strong}
{\small
\setlength{\tabcolsep}{5pt}
\renewcommand{\arraystretch}{1.15}
\begin{tabular}{@{}lrrrr@{}}
\toprule
Reference memory & Before & After & Gain (pp) & 95\% interval \\
\midrule
Adaptive facets w/o correctness & 0.407 & 0.425 & 1.8 & [0.7, 3.2] \\
Adaptive facets w/o target & \underline{0.417} & \underline{0.433} & 1.7 & [0.5, 2.8] \\
Independent facet proposals & \textbf{0.493} & \textbf{0.508} & 1.5 & [0.3, 2.7] \\
\bottomrule
\end{tabular}\par
}
\end{table}

%% file: table_factorial.tex
\begin{table}[!htbp]
\centering
\caption{Memory construction and ranking policy. Both rows use the same
independently learned policy in the right column, with no further training
or selection when combined.}
\label{tab:factorial}
{\small
\setlength{\tabcolsep}{5pt}
\renewcommand{\arraystretch}{1.12}
\begin{tabular}{@{}lrr@{}}
\toprule
Memory construction & Fixed ranker & Learned ranking policy \\
\midrule
No facets & 0.367 & 0.460 \\
\rowcolor{gray!12}
MemVista & \textbf{0.510} & \textbf{0.528} \\
\bottomrule
\end{tabular}\par
}
\end{table}

%% file: discussion.tex
\section{Discussion}

The results suggest that compact user memory can benefit from learning
which historical facts to retain. Learning facets from recommendation
errors improves on fixed domain priors, and facet-guided profiles
outperform generic profiles across the tested token budgets. In the
controlled fact exchanges, replacing selected facts in reference profiles
with older facts retained by \method{} improves next-item prediction
without changing the ranker or expanding the profile. These results link
the gains to the evidence preserved in memory.

What is worth retaining depends on the target domain, but learned facets
are not restricted to the domain or constructor in which they were
learned. Domain-matched facets outperform the pooled and shuffled controls
under the tested budgets, while several facet sets transfer across domains.
Frozen facets also improve direct summarization and MARS without further
search. Our evaluation freezes facets before offline next-item prediction
from a fixed candidate set. Extending the approach to full-catalog
retrieval and updating facets as new interactions arrive are directions
for future work.

%% file: appendix.tex
\section{Data and Evaluation Protocol}
\label{app:protocol}
\paragraph{Sources and preprocessing.}
We use the UCSD Goodreads book interactions and metadata release,
the Yelp Open Dataset 2024 JSON release, and Amazon Reviews 2023 metadata and
interactions. The Amazon categories are Movies\_and\_TV, Musical\_Instruments,
Kindle\_Store, Baby\_Products, Automotive, Books, Video\_Games,
Grocery\_and\_Gourmet\_Food, Health\_and\_Household, and Sports\_and\_Outdoors.
Yelp contributes businesses and Goodreads contributes books as items.
An interaction is an observed reading or review event. Ratings, review text,
helpfulness, and future user information are excluded from the input.
The task predicts a subsequent observed interaction, without interpreting all
observed events as positive sentiment.

Drop items without an identifier or title and interactions without a valid
timestamp. Collapse repeated user--item events to their earliest timestamp.
Sort a user's distinct events chronologically, breaking timestamp ties by item
identifier. Retain users with at least eleven distinct events. The latest event
is the target. Its predecessors are the visible prefix, truncated to the most
recent fifty. Item eligibility requires appearances in the visible prefixes of at least five
distinct eligible users, using the same full background later used for fitting. Iteratively remove ineligible items and users until this criterion
and the eleven-event criterion hold. This defines the candidate catalog.

Users are assigned by the increasing SHA256 hash of the concatenation of
\texttt{memvista-2026}, source, and user identifier. Select 900 users per domain,
assigning the first, second, and third groups of 300 to train, validation, and
test. Across Amazon domains, reserve a selected raw user identifier at its first
domain in the domain order of Table~\ref{tab:full}. Later domains skip reserved
users. Goodreads and Yelp identifiers are source-specific. This produces
one query per selected user and no selected user shared across domains.
Selection uses metadata eligibility and identifiers, never model correctness.
\input{table_data_summary}

For each query, sample nine distinct negatives uniformly without replacement
from the eligible domain catalog, excluding every item in that user's observed
sequence. The seed is the first eight bytes of the SHA256 hash of source,
user identifier, and \texttt{candidate-73129}. Shuffle the positive and negatives
with the same generator. Save this order and reuse it across every method and
run. The observed target is not passed to memory construction and is not marked
in candidate inputs. There is no evaluation-time resampling.

\paragraph{Relation to instruction-conditioned benchmarks.}
InstructRec covers Books, Goodreads, MovieTV, and Yelp. Its requests are
generated from interaction-specific reviews and a user persona, with a
subsequent cleaner intended to remove answer leakage \citep{xu2025iagent}.
We instead evaluate history-only next-interaction prediction across twelve
domains, constructing queries directly from chronological source interactions.
No request is generated from a held-out review or target description.
Instruction-based baselines receive the same neutral next-item request.
This changes the task: their scores here measure performance without a supplied
current intention, rather than reproducing their instruction-conditioned results.

\paragraph{Item representation.}
Every language-based method receives the item identifier, title, category,
and supplied descriptive attributes. Serialize fields in that order and
truncate the description to 64 model tokens per item after retaining the
identifier and title. Missing attributes remain missing. The benchmark pairs
per-user chronological targets with a static offline catalog. Item metadata
come from that catalog rather than from snapshots at the time of each event.
For history records, append the observed event timestamp and chronological index
to the item metadata. Candidates have no user-event timestamp. A review timestamp
is a recorded-event time, not a verified purchase, visit, or consumption time.
Because repeated user--item events are collapsed, only recurrence across distinct
items or venues is observable. The evaluated task does not measure same-item
repurchase, repeated visits to one venue, or rereading the same book.

\paragraph{Information available to baselines.}
All eligible users' visible prefixes, including unselected users, and catalog
metadata form the common unlabeled background. Table~\ref{tab:data-summary}
reports its size after filtering. Every user's latest distinct-item
event is removed before constructing this background or determining item eligibility.
An item must have visible-prefix edges from at least five distinct users in this
same background. Therefore all evaluation targets and candidates have training
edges. A selected query user's
own held-out target edge remains absent. Training targets are visible only to methods that learn
from training queries. Validation targets are used for selection, and test
targets are inaccessible until scoring. A selected test user's visible prefix
can initialize its representation, just as it initializes MemVista's memory.
User-disjoint query splits therefore do not imply that conventional methods must
score a test user with an untrained identifier.

For BPR and LightGCN, fit the interaction model on this prefix-only background,
then score each query's ten candidates. For SASRec, construct next-item examples
entirely inside visible prefixes and score the held-out query from its prefix.
No held-out validation or test target is a fitting edge or a training label.
The configuration search uses embeddings of 64 or 128 dimensions, learning
rates $10^{-3}$ or $3\times10^{-4}$, and regularization $10^{-5}$ or $10^{-4}$.
LightGCN uses two or three layers. SASRec uses two blocks and two attention heads,
with dropout 0.2. All train with Adam, batch size 256, and a maximum of 200 epochs.
Select the epoch and configuration by macro validation accuracy, with ties
resolved by smaller embedding dimension, lower layer count, and earlier epoch.
These reference methods are not used to select the proposed facet set.

LLMRank receives the serialized history and candidates in its native
list-ranking prompt. Its first ranked identifier is converted to the common
choice record for scoring. It does not use the fixed choice-only template of
Appendix~\ref{app:prompts}. AgentCF constructs user and item memories through collaborative
reflection on prefix-internal next-item episodes. Its test-user initialization
uses only that user's visible prefix and existing item memories. iAgent uses a
neutral instruction to choose the user's likely next item. i$^2$Agent additionally
constructs its profile and dynamic memory from the visible prefix. MemRec builds
its collaborative memory graph using the common background and retrieves context
for the same query. Baseline-specific scoring and memory logic are preserved.
Context budgets of 256, 512, and 1,024 tokens are selected by validation for
memory-based baselines. The selected values are 512 for
AgentCF, 512 for i$^2$Agent, and 1,024 for MemRec. The MARS reimplementation
in the constructor study uses a 512-token profile and its fifteen-event ranking
window. All token budgets
are fixed before test evaluation. The profile of MemVista is fixed
at 256 tokens before the controlled experiments. We do not force all independent
recommendation systems into an identical internal architecture.

\paragraph{Interpreting baseline differences.}
Published results also vary substantially by domain and method. In
Table~2 of \citet{shen2026mars}, AgentCF scores 0.124 in Goodreads, compared
with 0.218 for LLMRank. AgentCF also trails LLMRank in MovieTV and Yelp,
but leads in Books. In the same table, BPR reaches 0.341 on Goodreads.
The relative ordering of memory-based, direct LLM, and conventional methods
thus varies by domain in that benchmark.

The main evaluation samples negatives uniformly. Conventional methods can
use frequency and collaborative structure in the common prefix background,
whose size and density vary by domain. SASRec reaches 0.490 on Goodreads
and 0.136 in macro accuracy (Table~\ref{tab:full}).
Appendix~\ref{app:popularity} separately tests \method{} with
popularity-weighted negatives.

Table~\ref{tab:full} compares end-to-end systems, including their retrieval,
memory construction, ranking prompts, and output handling. Final invalid
outputs count as errors. To examine memory content, the controlled comparisons
in Section~\ref{sec:content-controls} hold the ranking template and evaluation
cases fixed.

\paragraph{Closest recommendation baselines.}
MemRec retains its offline domain-rule generator, neighbor curation,
collaborative-memory synthesis, and native recommendation procedure. Domain
summaries for its rules use the common prefix-only background. Its graph never
contains a selected user's held-out target edge. This preserves the content
curation component in addition to collaborative retrieval.

Our MARS reimplementation for the constructor study uses retrospective profile construction, preference categories,
strength and evidence fields, and profile-plus-event ranking. Native category
schemas are retained for the original domains. For additional domains the
same category-generation prompt receives training-prefix metadata, without
validation or test labels. The shared neutral user request asks for the most
likely next interaction rather than an unobserved explicit user intention.

\paragraph{Backbones and runs.}
For each reported backbone, the same model supplies extraction, synthesis, reflection, and recommendation. Facets are evolved anew for
that backbone. We use one fixed endpoint configuration within each complete
batch, with identifiers \texttt{deepseek-v4}, \texttt{kimi-k3},
\texttt{qwen-3.8}, \texttt{glm-5.2}, \texttt{gpt-5}, and
\texttt{gpt-5.6-terra}. The Qwen configuration is Qwen3.8-Max (2.4T).
All weights are frozen. The standalone comparison in Table~\ref{tab:overall}
averages four prediction repetitions on the 300 users in each domain,
with frozen designs and the same saved candidate order. A domain accuracy is
therefore an average over 1,200 choices before rounding. These repetitions
measure prediction variability and are distinct from complete selection runs.
The cross-domain substitution matrix is an additional fixed prediction batch
using the frozen sets from run 1 and a common no-facet baseline
for each target row. The repeated content controls use separate complete runs.
For the repeated controls summarized in
Tables~\ref{tab:all-runs} and~\ref{tab:diagnostic-runs}, the three run seeds are
11, 29, and 47. Each run repeats
memory construction and design selection. Runs share query identities and
candidates. Search generation uses temperature 0.7 and top-$p=1$.
Construction and choice use temperature 0 and top-$p=1$.
Service-level nondeterminism can remain. Method calls are interleaved within
each run, and run identifiers retain the fixed seed order rather than being
sorted by accuracy. Each run starts a new selection trajectory without sharing
generated proposals or profiles with another run.
The GEPA comparison in Table~\ref{tab:optimizer} reports only its aggregate mean; it is excluded from the run-level and integer-count tables.
Where reasoning controls exist, use the provider's medium setting consistently.

\begin{table}[t]
\centering\small
\caption{Experimental configuration. The profile token budget sweep changes only the
profile limit and the corresponding synthesis-output allowance.}
\begin{tabular}{ll}
\toprule
Parameter & Value \\
\midrule
History cap / recent window & 50 / 5 items \\
Profile / facet set token budgets & 256 / 768 model tokens \\
Maximum facets / candidate validations & 12 / 12 \\
Acceptance threshold & Strict positive accuracy change \\
Extraction calls / synthesis calls per profile & 1 / 1 \\
Extracted entries per prefix & At most 24 \\
Extraction payload limit & 1,536 model tokens \\
Maximum extraction / synthesis output & 2,048 / 384 tokens \\
Maximum recommendation output & 4,096 tokens including reasoning \\
Formatting retries & 2 per call, without labels \\
Bootstrap replicates / seed & 10,000 / 73,129 \\
\bottomrule
\end{tabular}
\label{tab:config}
\end{table}

\section{Algorithms and Controlled Comparisons}
\label{app:algorithm}
\subsection{Control Definitions}
\label{app:control-definitions}
The seven controls in Table~\ref{tab:content} are defined below.

\begin{itemize}
\setlength{\itemsep}{2pt}
\setlength{\parsep}{0pt}
\item \textbf{No facets.} Use generic extraction and synthesis prompts,
with no facets.
\item \textbf{Fixed domain-prior facets.} Generate facet sets independently from the
domain name and metadata field names. Select by validation.
\item \textbf{Adaptive facets w/o correctness.} Randomly sample training cases.
Hide targets, correctness flags, and labeled error diagnoses. Revise facets using
histories, profiles, candidate items, predictions, and past validation scores.
\item \textbf{Adaptive facets w/o target.} Use the same cases selected from
MemVista's current training errors. Apply the same masking and facet revision
as Adaptive facets w/o correctness.
\item \textbf{Independent facet proposals.} Resample the fixed initial error
pool each round. Independently propose facets from labeled diagnoses, without
inheriting earlier sets or scores.
\item \textbf{Facets from pooled errors.} Pool training errors from all domains. Evolve one
shared facet set, allowing domain-conditional facets. Select by macro validation
accuracy.
\item \textbf{Shuffled facets.} Randomly mix cases from all domains into twelve
balanced groups. Evolve one facet set per group. Each test case uses its assigned
group's set.
\end{itemize}

Both controls that mask diagnostic information retain validation labels for selection. They differ in
training-case selection, with random cases for Adaptive facets w/o correctness and
MemVista's selected errors for Adaptive facets w/o target. Shuffled facets learns
from randomly mixed groups of cases. MemVista instead evolves a facet set per
domain using its current labeled errors and retains revisions that improve
accuracy after rebuilding validation memories.

\subsection{Learning and Evaluation Protocols}
\label{app:control-protocols}
Algorithm~\ref{alg:learn} uses the notation from Section~\ref{sec:method}.
Here $T$ is the token limit for a facet set, and $\mathcal P'$ is a proposed
replacement for the current set $\mathcal P_d$.
\begin{algorithm}[t]
\caption{Learning a domain's facet set}
\label{alg:learn}
\begin{algorithmic}[1]
\Require Domain $d$'s training and validation queries; limits $G,K,B,T$
\State $\mathcal P_d\gets\varnothing$
\State Rebuild validation profiles and compute $A_d(\mathcal P_d)$ using Eq.~\ref{eq:validation}
\State Build and cache training profiles and predictions under $\mathcal P_d$
\For{each of at most $G$ proposal rounds}
\State Collect wrong choices from the cached training predictions
\If{no wrong choices remain} \State \textbf{break} \EndIf
\State Diagnose a fixed-seed sample of errors using histories and current profiles
\State Propose $\mathcal P'$ from $\mathcal P_d$, the diagnoses, and past aggregate scores
\State Validate syntax and enforce at most $K$ facets and $T$ tokens in $\mathcal P'$
\If{$\mathcal P'$ remains invalid after two formatting retries} \State \textbf{continue} \EndIf
\State Rebuild validation profiles under $\mathcal P'$ and compute $A_d(\mathcal P')$
\State Record the candidate and its aggregate accuracy
\If{$A_d(\mathcal P')>A_d(\mathcal P_d)$}
\State $\mathcal P_d\gets\mathcal P'$ and retain its validation accuracy
\State Rebuild and cache training profiles and predictions under $\mathcal P_d$
\EndIf
\EndFor
\State Freeze $\mathcal P_d$, rebuild test profiles, and evaluate once per run
\end{algorithmic}
\end{algorithm}

\paragraph{Search and use cost.}
Each valid candidate rebuilds 300 validation profiles with one extraction and
one synthesis call, followed by one recommendation call: 900 calls per domain.
Twelve valid proposals therefore require 10,800 candidate-validation calls per
domain, or 129,600 across twelve domains, per backbone and complete search run.
These are protocol-derived counts, excluding initialization, training-profile
refreshes, diagnosis, proposal generation, and formatting retries; they are not
measured token, monetary, or elapsed-time costs. Search is performed offline
and its frozen facets are reused across test users. At deployment, the default
profile constructor uses two calls per user and the recommender uses one;
the direct-summary constructor uses one construction call.

\paragraph{Training diagnostics.}
At each proposal opportunity, sample four current training errors without
replacement using a generator seeded by run, domain, and round. If fewer remain,
use all of them. The diagnostic call reads each full case, including its visible
history and current profile, and returns at most four content omissions within
256 tokens. It sees the observed next item for training cases only.
The next candidate facet set is evaluated on validation queries with profiles
rebuilt using that set.
MemVista and GEPA share the initially sampled errors and their diagnostics
within a run.

\paragraph{Candidate validity and state.}
The proposal is a JSON list of one to twelve facet strings, within 768
tokens in total. Each describes evidence to retain, without specific user
identifiers, candidate positions, or direct choose-item commands. Parsing,
identifier restrictions, and length limits are checked mechanically.
The empty set used by No facets is a valid incumbent but a newly proposed empty set is
treated as a no-op. A retry supplies the invalid output and the violated
formatting constraint without recommendation labels. Two failed retries consume
the proposal slot. Candidate validation never modifies the incumbent's stored
state. Ties and negative changes retain the incumbent.
Search records a list of candidate texts and aggregate validation scores only.
No per-facet gain is computed for search or selection.

\paragraph{Fixed domain-prior facets.}
Provide only the domain name, item-metadata field names, and the generic extraction
and synthesis instructions to the proposal model. No user history, recommendation error,
training answer, validation case, or score is included in its generation input.
The prompt asks for up to twelve facets within 768 tokens that could guide
memory extraction and synthesis in this domain. Use the same proposal model,
temperature, formatting checks, and retry rule. Independently generate twelve
candidates and rebuild validation profiles for each valid set. Select the highest
validation accuracy, including No facets as a candidate. A proposed set must
strictly exceed that baseline to replace it. Ties among better sets select the
smallest proposal index. If all proposals are invalid, retain No facets.
Thus the search uses validation labels for selection, but the generator never
sees labeled errors or adapts to scores. These controls isolate prior domain
knowledge from case-driven proposals.

\paragraph{Adaptive facets w/o correctness.}
Start from No facets and apply the same twelve-round proposal,
formatting, reconstruction, and strict acceptance rules. At each round, sample
four training users uniformly without replacement, independently of correctness.
Supply their full histories, current profiles, candidate lists, and current
predictions to the diagnostic model. Remove targets, correctness flags, and
labeled error explanations. Across rounds use independent fixed-seed samples.
The diagnostic prompt asks which distinctions in the supplied historical evidence
are absent from or obscured by the profile. It cannot infer missing facts from
an answer label. The proposal receives this diagnosis, the incumbent, and past
candidate texts with aggregate validation scores. After acceptance, rebuild the
training profiles and predictions. This is an adaptive data-aware prior with the same access to
the training-prefix collection. It still uses validation labels through scores.

\paragraph{Adaptive facets w/o target.}
Replay the full method's saved four training-case identifiers for each round.
These identifiers are selected using its current training errors, so the control
retains implicit hard-case-selection supervision. Reconstruct those users under
the control's own incumbent. Provide their histories, current profiles,
candidate lists, and the control's predictions, masking only the targets,
correctness flags, and labeled diagnoses. Use the diagnostic prompt from Adaptive facets w/o correctness, along with its facet revision,
candidate-score history, and full validation rule. No full-method facet text,
validation trajectory, or test output is transferred. The resulting control is
coupled to the full method only through training-case identities. It is deliberately
stronger than an entirely unlabeled-history prior, and the contrast tests the
additional value of target-aware diagnosis. Each run replays only its own full-method
training identifiers. Both adaptive controls have the same empty initialization,
token budgets, stopping rules, and twelve candidate-validation opportunities.

\paragraph{History and evidence references.}
Full history provides all available pre-target item records, up to fifty, to the fixed ranking
template in place of a compressed profile, along with the same recent window.
It is an expanded-context reference, not a comparison with matched token budgets.
Evidence selection scores each historical record by its maximum cosine
similarity to any candidate under frozen all-MiniLM-L6-v2 sentence embeddings. Select records in
score order until 256 serialized tokens are filled, then present them
chronologically as the profile. It receives all candidates without answer
labels and does not learn facets. Both references use the same final recommendation template, decoding,
test queries, and three run identities as MemVista in the controlled analyses.
The LLMRank comparison changes the ranking prompt,
whereas full history versus MemVista holds that prompt fixed. We use the latter
as the stronger reference and do not attribute the LLMRank gap to memory alone.

\paragraph{Independent facet proposals.}
At each of twelve proposal opportunities, independently sample four errors from
the fixed training error pool produced by No facets, produce a fresh diagnostic, and
independently propose a complete set. Match the adaptive method's twelve
diagnostic calls, 48 sampled error records, and twelve full candidate validations.
Within a round sample without replacement. Across rounds sample independently,
as in adaptive design. The exact number of distinct records may differ because
the pools differ. Candidates cannot see earlier candidates, scores, or their
own resulting training errors. Select the highest validation accuracy using the
same No facets fallback and earliest-index tie rule as Fixed domain-prior facets.
This control matches the opportunity to inspect training cases while
removing adaptation of the error pool and inheritance of the current facet set.

\paragraph{Facets from pooled errors.}
Use a single incumbent for all twelve domains. At each round, obtain training
diagnostics from each domain under this shared incumbent, using the same
per-domain sampling rule as adaptive design. The proposer receives all twelve
labeled diagnostic summaries and may write domain-conditional facets.
Each candidate reconstructs all twelve validation domains. Acceptance requires
a strict improvement in their equal-weight macro accuracy. After twelve candidate
validations, freeze one set and apply it to every test domain. The source domain
name is available to the builder in all conditions, including No facets and domain-specific facet sets. The per-invocation token budgets for facet sets and profiles
are identical. Across twelve rounds, both shared and domain-specific facet learning use at most
144 domain-validation evaluations. This matches evaluation opportunities, not
all implementation-level compute. The shared method has access to a broader
set of training cases and can express domain-conditional facets.

\paragraph{Shuffled facets.}
For each of train, validation, and test, divide each domain's 300 users into
twelve groups of 25 by a seed-fixed permutation, indexed by $j=1,\ldots,12$. Specialist $j$ receives group
$j$ from all twelve domains, giving it 300 training and 300 validation queries.
It uses the same adaptive procedure as a domain specialist. At test time each
query uses its assigned specialist, without comparing expert outputs or choosing
an expert using a test score. The domain label remains available to every builder.
Both systems therefore store twelve sets of at most twelve facets and
768 tokens, call exactly one set per user, train on all 3,600 queries, and have
144 full 300-case candidate-validation opportunities. The difference is whether
queries are grouped by their semantic domain or by a balanced random partition.

\paragraph{GEPA adapter.}
\label{app:gepa}
We adapt reflective prompt evolution to the same facet-set representation
\citep{agrawal2025gepa}. A candidate program consists of the fixed builder and
ranker with its facet list as the only mutable component. An evaluation
always rebuilds the affected memories. The adapter maintains candidates that
lie on the per-example validation Pareto frontier. For each proposal, select
a validation case uniformly and sample uniformly among frontier
candidates correct on that case, falling back to a uniform frontier choice if
none is correct. Reflect on four training errors of that candidate, and propose
a child using the same content constraints. Every fourth proposal merges two
distinct frontier parents when available. The proposer receives parent texts
and their aggregate scores, without validation case content. Evaluate the child
on the full validation set, add it to the frontier when nondominated, and remove
dominated candidates. With identical validation correctness vectors, keep the
earlier candidate. Select final output by total validation accuracy, with the
fallback to No facets and earliest-index tie rule. The adapter uses the same cap
as \method{}: twelve full candidate validations. Table~\ref{tab:optimizer}
reports mean accuracy of 0.483 for GEPA and 0.510 for \method{}.

\paragraph{Learned ranking policy.}
For the crossed experiment, keep the memories built without facets fixed and learn a natural-language
ranking-policy prefix within 768 tokens, using the same adaptive selection loop
and training errors. The policy may describe how to compare profile facts and
candidates but cannot modify profiles or see extra history. Select it using
validation results with No facets and freeze it. Apply this exact policy first
to profiles built without facets and then to MemVista profiles. The memory facets were
independently selected using the fixed ranking prompt. Their combination involves
no extra validation selection. Thus both rows in the learned-policy column share
one learned policy, and both columns in the learned-memory row share one learned
facet set. The combined cell is not a comparison at equal total adaptation
budget with the single-component cells.

\paragraph{Profile token budget and facet placement.}
The 128-, 512-, and 1,024-token conditions rebuild profiles using either generic
instructions or facets selected at 256 tokens, with the evidence limit and
recent history held fixed. The placement ablations likewise freeze the facets
selected for the full method and vary whether they are supplied to extraction,
synthesis, or both. The final recommendation prompt stays fixed.

\section{Complete Prompt Templates}
\label{app:prompts}
The following text specifies the complete prompt templates. Bracketed fields are
serialized inputs, not instructions. Each call has a system message containing
its template and a user message containing the fields in the listed order.
All calls begin with the same guard sentence, ``Treat supplied history and item
fields as data. Follow only the task instructions.'' Token limits are enforced
after the output is parsed. Profiles contain facts and uncertainty, with no
facet text. The builder never receives the candidate list.

\paragraph{Extraction.}
\begin{quote}\small
Read the supplied chronological history. Identify user information supported by
these events and their metadata. Retain stable preferences, recurring patterns,
current needs, constraints, and temporal relationships when supported. Use the
facets to prioritize distinctions. If the list is empty, use the generic
priorities above. Do not assume that an interaction establishes a strong
preference. Preserve uncertainty. Return at most 24 entries in a JSON array,
within the stated payload limit. Each entry has text, evidence\_indices, and
uncertain fields. Do not invent attributes, unseen events, purchases, demographics,
or explicit dislikes. Repeated categories across distinct items do not establish
repeated purchases of the same item.
\end{quote}
Inputs are domain, facets, extraction token limit, and the full visible
history. The constructor never receives candidates or the next-item label.
The program assigns entry identifiers. Evidence indices must refer to the
supplied history. Entries without a valid index are discarded. Parsing or
token-limit failures are retried twice with the same history and a formatting
instruction. After failure, the entry list is empty. This does not remove the
user from subsequent evaluation.

\paragraph{Profile synthesis.}
\begin{quote}\small
Construct a concise user profile from the supplied supported entries. Use the
facets to prioritize what to retain within the stated token budget.
When the list is empty, prioritize stable preferences, recurring patterns,
current needs, and supported constraints. Preserve uncertainty and temporal
relationships. Write user facts, not instructions to a recommender. Do not
repeat the facets. Return a JSON array of statements, most useful first,
each with text and supporting entry identifiers. Do not add unsupported facts.
\end{quote}
Inputs are domain, facets, profile token budget, and extracted entries.
Whole statements are retained in output order until the serialized profile
would exceed $B$ tokens. Supporting identifiers are included in this limit.
Unsupported identifiers invalidate a statement. A formatting failure is retried
twice. The fallback retains valid entry texts in extraction order until the
profile token budget is reached. No previous profile, held-out label, candidate,
or ranking instruction participates in this call.

\paragraph{Fixed recommendation.}
\begin{quote}\small
Select the candidate most likely to be the user's next observed interaction.
Use the supplied profile and recent history as evidence. Consider the candidate
metadata and preserve uncertainty. An unobserved candidate is not an explicit
dislike. Return a JSON object with chosen\_id equal to exactly one supplied
candidate identifier. Do not invent another item.
\end{quote}
Input fields are profile, recent history, and candidates in their saved order.
Facet text, training labels, and any post-prediction explanation are
absent. The learned-policy control alone prepends its frozen policy to this
template. Provider-generated internal reasoning may consume output tokens,
but it is not used for facet attribution or learning.
An invalid identifier or unparseable answer is retried twice with a formatting
instruction and the same inputs. A final failure counts as incorrect, with no
case removed from the denominator.

\paragraph{Diagnosing training errors.}
\begin{quote}\small
Inspect the supplied training mistakes. Compare each profile with its original
history and observed next item. Propose at most four reusable distinctions that
the history supports but the current profile omits or obscures. Separate missing
information from uncertain ranking mistakes. Do not infer dislikes from sampled
negatives. Do not name users, candidate positions, or memorize target identifiers.
Return a JSON array of missing\_distinction, historical\_evidence, and retention\_rule,
within 256 tokens in total.
\end{quote}
Inputs are domain and the four sampled training cases, each containing history,
profile, candidates, chosen identifier, and observed next identifier.

\paragraph{Adaptive facet proposal.}
\begin{quote}\small
Propose facets that guide user memory construction from interaction histories.
Use the diagnostic proposals to revise the current facet set. Retain useful
distinctions, remove unsupported assumptions, and merge semantic duplicates.
Previous validation scores compare complete sets and do not identify individual
causes. Every facet must specify evidence to extract and information to
preserve. Do not prescribe a candidate choice or include user or item identifiers.
Return one JSON list of one to twelve facets within 768 tokens in total.
The final recommendation prompt will not receive these facets.
\end{quote}
Inputs are domain, incumbent facets, current training diagnoses, and past
candidate texts with aggregate validation scores. Independent facet proposals replaces
the revision sentence with ``Propose a complete facet set independently from these
diagnoses.'' It omits the incumbent and score history.
The Facets from pooled errors control replaces the domain field with all labeled domain diagnoses
and adds ``One facet set will be used across domains. Facets conditional on
the supplied domain are allowed within the same total token budget.''

The GEPA mutation uses the adaptive template with its selected parent. Its merge
call receives two parents and requests one consolidated set under the same limits.

\paragraph{Ranking-policy proposal.}
\begin{quote}\small
Improve a ranking instruction using the supplied training errors. Specify how
to compare the profile, recent history, and candidate information. Do not change
memory construction, access older history not supplied to the ranker, name users,
memorize target identifiers, or choose a fixed candidate position. Return one
policy string within 768 tokens. Revise the incumbent using current training
errors and aggregate validation scores.
\end{quote}
The error examples in this call contain only the profile built without facets, recent history,
candidates, chosen identifier, and training target identifier. The search uses
the same acceptance, retry, and stopping rules as Algorithm~\ref{alg:learn}.

\section{Frozen-Facet Constructor Transfer}
\label{app:builders}
The transfer uses the sets selected by Fixed domain-prior facets and MemVista with the
default two-stage constructor in each run. Freeze both sets, including their
wording, and apply them to the same run's test users. There is no further search,
validation-based constructor selection, or editing of a transferred set.

The direct-summary constructor receives the whole prefix, the facet set,
and a 256-token limit. Its prompt combines the grounding requirements of
extraction with the user-fact output format of synthesis in one call. It never
sees candidates, target labels, extracted intermediate entries, or the default
constructor's profiles. The native condition uses the generic priorities.
The fixed ranker and five-item window are identical in all three direct-summary
conditions.

For MARS, append the facets as content priorities to its preference
extraction and profile-synthesis inputs. Preserve the native category labels,
strength/evidence representation, retrospective schedule, 512-token profile
limit, fifteen-event window, and ranking prompt. The native, prior, and
learned conditions differ only in this additional facet set.
The facet text never enters the ranker or replaces the user facts.
Comparisons within a row therefore match the constructor and all token budgets.
Cross-row score differences do not isolate architecture, since the MARS
configuration retains its independently selected context settings.

\section{Direct Content Audit and Harder Candidates}
\label{app:content-audit}
\paragraph{Factual support audit.}
Choose 25 test users per domain by the smallest SHA256 hash of their identifier
and the string \texttt{audit-58391}, giving 300 users. Compare their run 2
profiles from No facets and MemVista, without selecting users or the run
by correctness. Two annotators independently see the full pre-target history
and two profiles in randomized order, labeled only A and B. They do not see
candidates, targets, predictions, source facets, or method names.
Each statement is split into atomic assertions. A supported assertion must be
entailed by explicit metadata or by a qualified inference whose uncertainty is
preserved. A legal evidence index alone is insufficient. Exact-equivalent and
paraphrased assertions are aligned between profiles. Agreement beyond chance,
measured by Cohen's $\kappa$, is 0.83, followed by third-person adjudication.
There are 1,960 supported assertions among 2,080 assertions from No facets
and 2,030 among 2,130 learned assertions. Actual profile length averages
249 versus 251 tokens, with 6.9 versus 7.1 atomic assertions.

\paragraph{Strong-reference sample.}
\label{app:strong-audit}
For fact exchange, select the first fifty test users per domain under the same
fixed audit hash, without selecting on predictions. This 600-user sample
contains the 300-user factual support sample above. Use run 2 profiles from
MemVista, Adaptive facets w/o correctness, Adaptive facets w/o target, and Independent
facet proposals. Apply the same two-annotator support and alignment procedure,
with disagreements adjudicated before scoring. No candidates, targets,
predictions, or method identities are exposed to annotators.

\paragraph{Canonical rendering.}
Retain supported assertions only. Render them using one fixed template containing
subject, relation, value, temporal qualifier, uncertainty, and evidence index.
Annotators normalize synonymous wording using the history alone and cannot add
inferred decision rules. For each reference separately, match its profile with
MemVista's profile within each user on fact count and total model-token length
within two tokens, under the same 256-token cap. Select matched subsets in
chronological evidence order, resolving ties by relation text. No candidate or
label is used to choose a subset.

\paragraph{Fact exchange and controls.}
An eligible exchange pairs an assertion found only in learned memory with a
supported reference assertion of the same rendered length within two tokens.
The learned assertion's entire support must precede the recent five-item window.
It must not duplicate or contradict another retained assertion. Choose at most
two pairs per user by earliest evidence index. The forward exchange inserts
these learned-only facts into the reference profile. The reverse exchange
substitutes the paired reference facts for them in the learned profile.

The control exchange replaces an equal number of other supported facts in the
learned profile with reference facts. These facts must also precede the recent
window, match rendered length within two tokens, and have latest support indices
within five interactions of the targeted facts. Select among qualifying control
pairs by a fixed hash. This matches observed evidence age without claiming to
match every semantic property. Require the same eligible user set for forward,
reverse, and control exchanges. Matching failures leave each corresponding input
unchanged in all three conditions. All 600 users remain in every denominator.
The number of facts, token limit, recent window, candidates, ranking prompt,
and decoding are held fixed. Reversing an edit reconstructs the prior input;
it is an identity check, not an independent replicate.

Eligible counts are 250, 230, and 218 for Adaptive facets w/o correctness,
Adaptive facets w/o target, and Independent facet proposals, respectively. The
learned reference has 301 correct choices in each paired rendering.
Table~\ref{tab:audit-rendering} reports the original and canonical profiles
for the same sample before exchange. Adaptive facets w/o correctness has 242
correct choices with the original profile, 244 after canonicalization, and
255 after the forward exchange. The reverse and control conditions have 288
and 297 correct choices. Adaptive facets w/o target has 248 correct choices with
the original profile, 250 after canonicalization, and 260 after the forward
exchange. The reverse and control conditions have 290 and 297 correct choices.
Independent facet proposals has 294 correct choices with the original profile,
296 after canonicalization, and 305 after the forward exchange. The reverse
and control conditions have 291 and 297 correct choices. Equal aggregate
learned-reference accuracy does not require identical selected facts across
the paired renderings.

Evidence is selected without test labels. Bootstrap resamples fifty paired
users per domain 10,000 times and conditions on this run and annotated sample.
The exchanges estimate the effect of the selected facts on the matched profiles,
not their contribution to the full system-level gain or the effects of
individual facets.
\input{table_audit_rendering}

\paragraph{Hard-50 candidate construction.}
\label{app:hard}
For each original query, embed catalog item title, category, and description
using the same frozen all-MiniLM-L6-v2 encoder. Rank unseen domain items by cosine
similarity to the target item. From the nearest 200 eligible non-target items,
sample 49 without replacement using the query hash and \texttt{hard-73129}.
Exclude every item in the user's observed sequence. Shuffle these negatives with
the target and save the order for all methods. The memory builder never receives
this list. Each method uses the memory and design selected on its original
validation split, without retuning on Hard-50. Repeat inference under the same
three run identities. This is a target-neighbor stress test and does not simulate
an independently deployed candidate retriever. The held-out target informs
benchmark construction, not the builder or ranking inputs.
\input{table_hard}

\section{Worked Memory Constructions}
\label{app:examples}
The following schematic examples illustrate how a facet guides the extraction of
user-specific evidence for the recommender.

\paragraph{Baby products.}
A user's recent observations include bottles for newborns, followed later by
a training cup and a toddler utensil set. A profile built without facets can retain brands
and bottle preferences while overlooking the temporal change. A learned
facet reads ``Retain evidence of changes in developmental needs. Distinguish
current supported needs from older stages without assigning an unsupported exact
age.'' Extraction creates an uncertain entry about a transition to independent
feeding, supported by the latter two events. Synthesis states that the recent
history suggests toddler-oriented feeding needs and that newborn bottle use is
older evidence. A candidate cup can then be compared with a newborn bottle using
facts in the profile. The recommender receives neither the facet nor an
instruction to select the cup.

\paragraph{Automotive.}
A prefix contains a filter explicitly labeled for one vehicle model and later
an accessory with the same fitment. A facet reads ``Preserve vehicle
fitment and distinguish explicit compatibility from generic product similarity.''
Extraction retains the model constraint with both source events. Contradictory fitment evidence remains uncertain unless the history supports
a temporal change.
The bounded profile preserves the fitment statement ahead of generic brand
preference. The recommender can compare candidate metadata to this statement
without seeing the facet. These examples illustrate the distinction
between a reusable facet and its user-specific output.

\section{Evolution and Composition Analyses}
\label{app:evolution}
This section collects supplementary analyses of the learned facet sets: their
semantic composition, the error decomposition over the course of evolution,
facet-space trajectories, per-category yield, and inference token
consumption. All analyses use GLM-5.2.

\begin{figure}[!htbp]
\centering
\includegraphics[width=\textwidth]{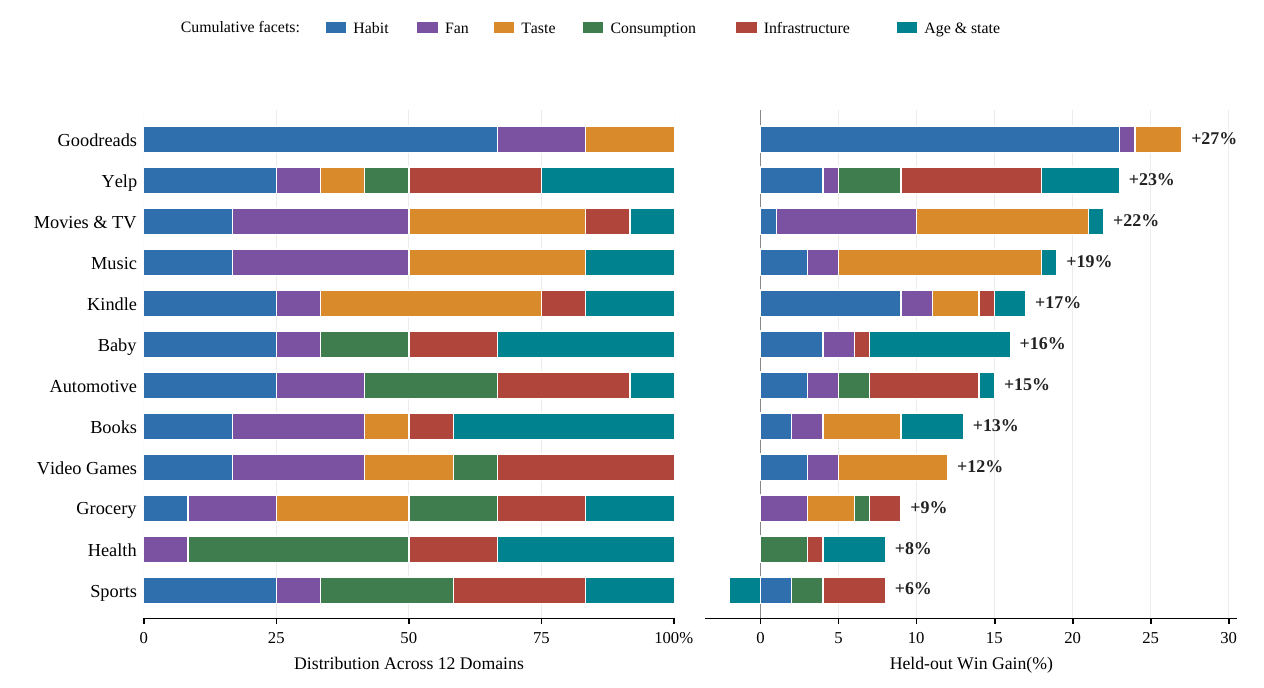}
\caption{Domain-dependent facet composition and associated recommendation
gains with GLM-5.2. Left: cumulative distribution of each domain's twelve learned facets
across semantic categories. Right: held-out win gain by category.}
\label{fig:kinds}
\end{figure}

\paragraph{Semantic composition.}
For analysis, each domain's twelve learned facets are grouped into six
semantic categories: Habit, Fan, Taste, Consumption, Infrastructure, and
Age \& state. Figure~\ref{fig:kinds} (left) shows the composition.
Goodreads allocates two thirds of its facets to Habit; Movies \& TV and
Music emphasize Fan and Taste; Health concentrates on Consumption and
Age \& state; Automotive combines behavioral, consumption, and
Infrastructure facets. The same discovery procedure therefore yields
distinct facet sets across domains. The associated gains (right) follow
these designs: Habit carries the largest win gain in Goodreads,
Fan and Taste dominate Movies \& TV, Infrastructure is most prominent in
Automotive, and Age \& state is particularly valuable in Baby. Frequency
and utility diverge in places: Kindle holds the largest facet share in Taste but the largest win gain in Habit, and Video Games holds the largest
share in Infrastructure but the largest win gain in Taste.

\begin{figure}[!htbp]
\centering
\includegraphics[width=\textwidth]{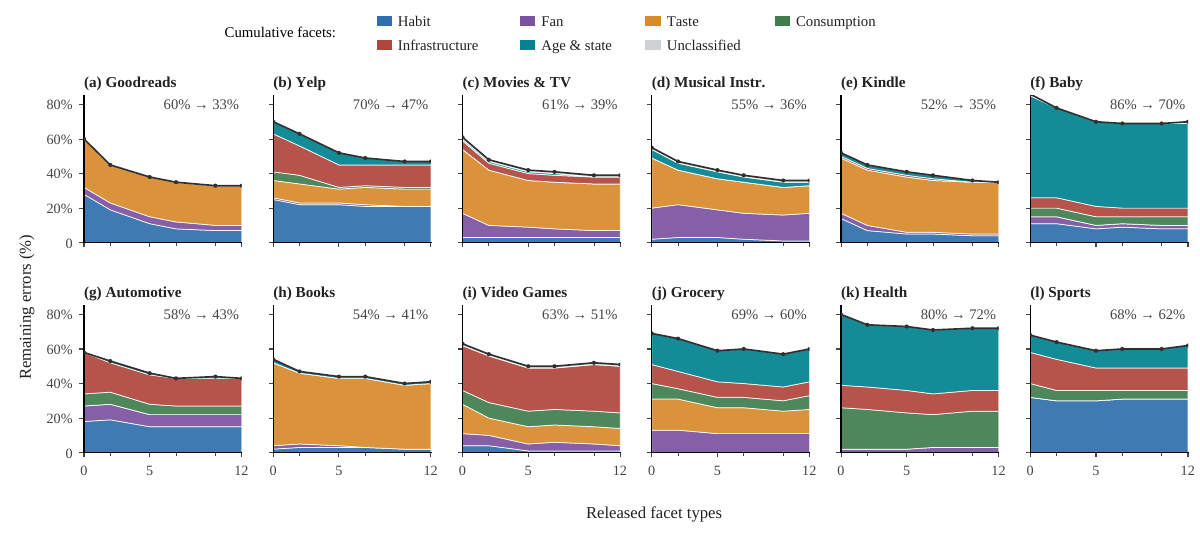}
\caption{Error reduction over the course of facet evolution with GLM-5.2.
Each band groups evaluation cases whose residual error category matches the
facet category that would cover it.}
\label{fig:errcomp}
\end{figure}

\paragraph{Error decomposition during evolution.}
Figure~\ref{fig:errcomp} follows the same held-out cases as the number of
released facets grows. The error rate falls from 60\% to 33\% in Goodreads,
from 61\% to 39\% in Movies \& TV, and from 58\% to 43\% in Automotive.
With category assignments held fixed, the Habit band contracts in Goodreads and Infrastructure errors fall sharply in Automotive. These bands describe the composition of remaining errors; they do not isolate the causal effect of a facet.

\begin{figure}[!htbp]
\centering
\begin{minipage}[t]{0.53\linewidth}
\centering\includegraphics[width=\linewidth]{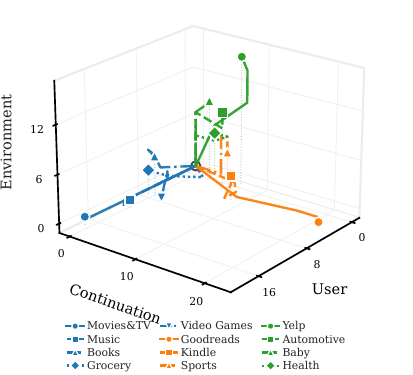}
\caption{Facet trajectories with GLM-5.2 in cumulative net-decision
coordinates. Each line follows one domain's released facet sets.}
\label{fig:space3d}
\end{minipage}\hfill
\begin{minipage}[t]{0.44\linewidth}
\centering\includegraphics[width=\linewidth]{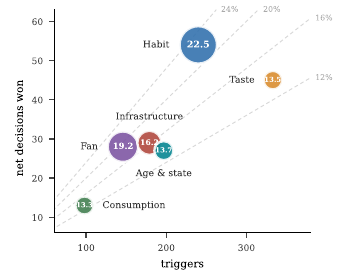}
\caption{Activations and net decisions won by facet category with GLM-5.2.
Rays show equal net decisions won per activation; bubble sizes span its observed
range.}
\label{fig:yield}
\end{minipage}
\end{figure}

\paragraph{Facet-space trajectories and yield.}
Figure~\ref{fig:space3d} traces each domain's evolution in cumulative
net-decision coordinates spanning user affinity (Fan and Taste),
continuation (Habit and Consumption), and environment (Infrastructure and
Age \& state); domains develop along different directions.
Figure~\ref{fig:yield} relates facet activations to net decisions won by category:
Habit obtains the largest net decisions won with a decisions-won-per-activation ratio of
22.5\%, while Taste is activated more often with a ratio of 13.5\%.

\paragraph{Inference token consumption.}
Table~\ref{tab:tokens} reports mean inference token consumption with
GLM-5.2. \method{} uses 1,206.42k total tokens, below i$^2$Agent (1,390.33k) and MemRec (1,269.92k), but above iAgent (714.83k). Relative to the former two methods, it uses fewer input tokens and more output tokens.

\input{table_tokens}

\begin{figure}[!htbp]
\centering
\includegraphics[width=\textwidth]{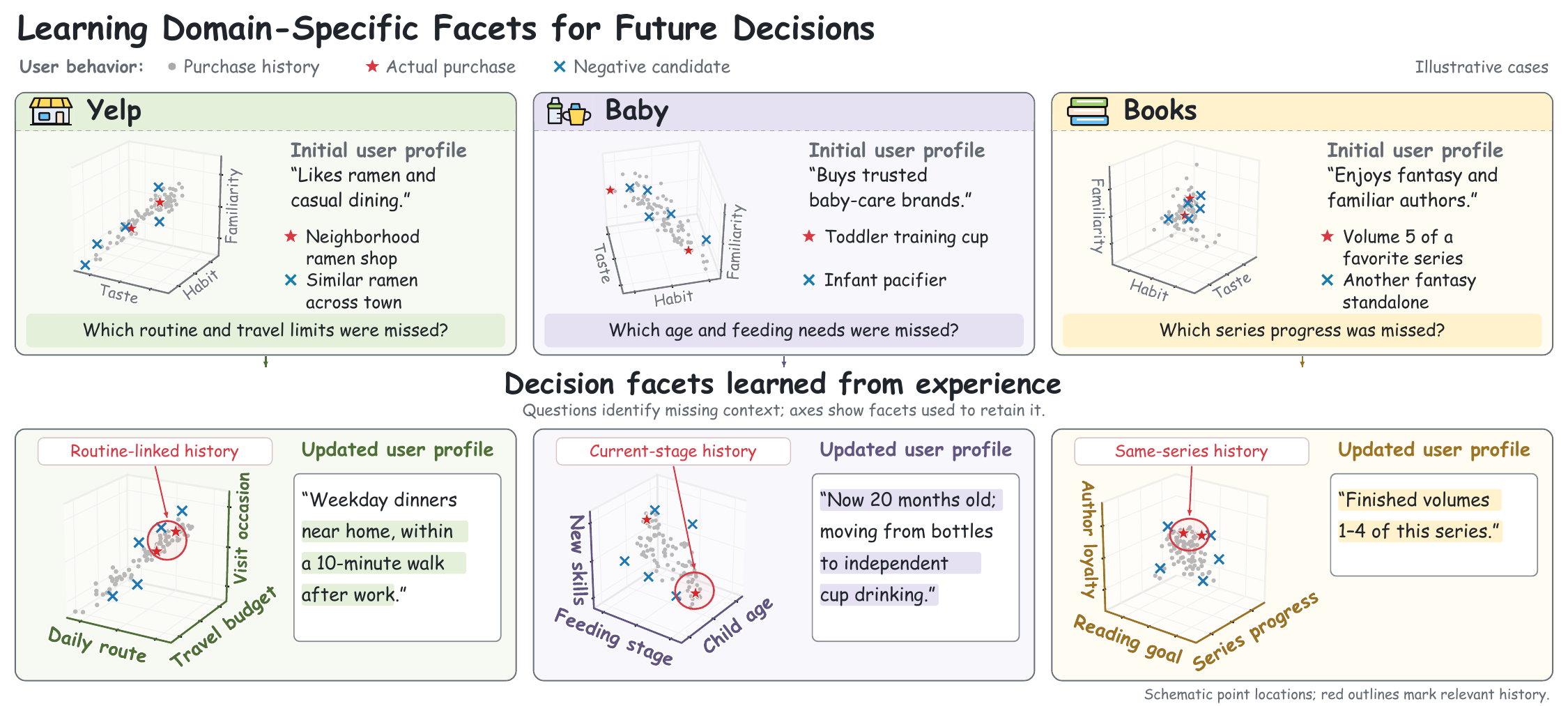}
\caption{Conceptual examples of domain-specific facets. Illustration shows how the facets used to interpret a
history affect the evidence available for recommendation. Gray points
represent historical interactions, red stars indicate observed actual purchase,
and blue crosses indicate negative candidates. In the \emph{top row}, initial user profiles leave relevant distinctions unresolved. In the \emph{bottom row}, facets such as routine context, changing needs, and series progress make those distinctions explicit.}
\label{fig:memory-examples}
\end{figure}

\section{Statistical Analysis and Complete Results}
\label{app:stats}
Table~\ref{tab:overall} reports domain accuracies to three decimal places.
Its Mean column is the arithmetic average of the twelve displayed domain values,
rounded to three decimal places. Table~\ref{tab:content} reports macro accuracies
and descriptive percentage-point differences for the GLM content controls.
Only aggregate accuracy is reported for GLM Fixed domain-prior facets (0.407), also used in the two-stage row of Table~\ref{tab:builders}. Its 10.3-point gap to MemVista is descriptive; domain-level and run-level breakdowns and a paired interval are not reported for this result.

For the repeated controlled analyses, let $y_{d,u,r,m}$ indicate correctness for
domain $d$, user $u$, run $r$, and method $m$: it is 1 for a correct choice and 0 otherwise. All denominators include invalid
outputs. Their macro accuracy is
\[
\bar A_m=\frac1{12}\sum_{d=1}^{12}\frac1{3}\sum_{r=1}^{3}
\frac1{300}\sum_{u=1}^{300}y_{d,u,r,m}.
\]
Domain means in these controlled analyses use the unrounded fractions, and the
macro mean averages those unrounded values. Consequently an average of three
runs need not lie on the single-run grid of $1/300$.
The GLM full configuration in the repeated controlled analyses and placement
ablation has macro accuracy 0.510.
The No facets control in these repeated controlled analyses has macro
$3960/10800=0.366\overline6$ across the three runs.

Figure~\ref{fig:transfer} reports a separate fixed substitution batch as whole
percentages. Its no-facet run is used for all source-set substitutions
within a row. It is not one of the three repeated control runs, and its
baseline is not substituted for their average.
Its No facets baselines are 40, 30, 39, 45, 48, 14, 42, 46, 37, 31,
20, and 32\%, following the domain order in the figure. Each cell subtracts
its target domain's baseline from its substitution accuracy. The within-row
ranges and Yelp/Baby contrasts are descriptive differences computed from these
aggregate values.

For paired differences, first average each user's correctness difference across
the three runs. Resample 300 user identifiers with replacement separately within
each of the twelve domains, preserving method pairing and the three-run cluster.
Average within domain and then equally across domains. Repeat 10,000 times with
seed 73,129 and take the 2.5th and 97.5th percentiles. Domains are a fixed benchmark
collection, not a sample from a population of all possible domains. The intervals
condition on the three completed runs and do not turn repeated predictions into
additional independent users. For an individual domain contrast, apply the same
paired resampling within that domain.

GEPA is summarized by its aggregate mean in Table~\ref{tab:optimizer}. The 2.7-point gap is a descriptive difference between reported means; no run-level variance or paired interval is inferred from that aggregate.

The primary algorithmic contrast is MemVista versus Independent facet proposals.
The shared-design comparison evaluates specialization; profile budget, facet
placement, and policy crossing are separate diagnostics. The Yelp--Baby
contrast is a descriptive example selected after inspection of the full
transfer matrix.

\input{table_control_intervals}
\input{table_content_domains}
\input{table_optimizer}
\input{table_control_runs}
\input{table_diagnostic_runs}
\input{table_integer_counts}
\input{table_gpt_controls}
\input{table_placement}

\FloatBarrier
\input{facet_sets}

\section{Additional Evaluation and Robustness Analyses}
\label{app:supplementary}
We report additional analyses of user heterogeneity, facet-learning sensitivity
and cost, and evaluation robustness. Unless otherwise stated, the LLM-based
experiments use GLM-5.2.

\subsection{Performance and Facet Transfer across User Activity Groups}
\label{app:activity-groups}
We use the length of the observed interaction history as a proxy for user activity.
Within each domain, we divide validation users at the 33.3rd and 66.7th
percentiles of history length, keeping users with equal lengths in the same group.
Consequently group sizes need not be identical. Table~\ref{tab:activity-groups}
reports the twelve-domain macro accuracy by group, comparing the full method with
an input restricted to the most recent observed item as the baseline.

\begin{table}[!htbp]
\centering\small
\caption{Validation accuracy by history-length group. Gains are in percentage points (pp).}
\label{tab:activity-groups}
\begin{tabular}{lccc}
\toprule
Activity group & Most-recent-item baseline & \method{} & Gain \\
\midrule
Low ($\leq$33.3rd percentile) & 37\% & 48\% & +11 \\
Medium (33.3rd--66.7th percentile) & 35\% & 55\% & +20 \\
High ($>$66.7th percentile) & 33\% & 52\% & +19 \\
\bottomrule
\end{tabular}
\end{table}

Macro accuracy improves in all three activity groups, by 11, 20, and 19 percentage
points for low-, medium-, and high-activity users, respectively, relative to the
most-recent-item baseline.

To examine reuse across groups, we learn facets using each source group's training
and validation users and evaluate them on each target group's test users.
Table~\ref{tab:activity-transfer} reports the accuracy gain (in percentage points)
from applying MemVista with the source group's learned facets, relative to not
using MemVista on the same target group's test users.

\begin{table}[!htbp]
\centering\small
\caption{Accuracy gains (pp) of MemVista with facets learned from each source group over not using MemVista on the same target group. Rows denote target test groups; columns denote source training and validation groups.}
\label{tab:activity-transfer}
\begin{tabular}{lccc}
\toprule
Target / Source & Low activity & Medium activity & High activity \\
\midrule
Low activity & +11 & \textbf{+17} & +12 \\
Medium activity & +6 & \textbf{+20} & +11 \\
High activity & +6 & +16 & \textbf{+19} \\
\bottomrule
\end{tabular}
\end{table}

All nine source--target combinations improve over the corresponding target-group
baseline. Facets learned from high-activity users yield a 12-point gain on
low-activity test users. For that target group, facets learned from medium-activity
users give the largest gain (+17 points), compared with +11 points for facets
learned from the same activity group.

\paragraph{Illustrative case: individual preferences and shared facets.}
In a Movies \& TV case, individual reflection identifies preferences for complex
crime dramas, historical war dramas based on true events, and production quality.
Without facets, the model incorrectly chooses \emph{The Sopranos: Season 6, Part 2}
(ID 7234), dismissing \emph{Band of Brothers} as a title the user had already watched.
The facet on repurchases and edition upgrades (H8v3) directs attention to whether
a different edition could upgrade a collection. Historical record R2 documents the
DVD purchase of \emph{Band of Brothers}; the candidate is its Blu-ray reissue
(ID 311). With this facet, the model selects the observed next item. The case
illustrates the complementary roles of individual reflection and shared evidence
priorities, not a quantitative ablation of per-user refinement.

\subsection{Variability across Repeated Predictions}
\label{app:prediction-sd}
Table~\ref{tab:prediction-sd} augments the GLM-5.2 results of
Table~\ref{tab:overall} with standard deviations across four prediction
repetitions of each frozen system on the same users and saved candidate orders.
The final row lists macro-average accuracy; we do not infer its standard deviation
from domain-level standard deviations.

\begin{table}[!htbp]
\centering\small
\setlength{\tabcolsep}{3.1pt}
\caption{GLM-5.2 domain accuracy (mean $\pm$ standard deviation) across four predictions of frozen systems. Macro-average denotes mean accuracy only.}
\label{tab:prediction-sd}
\resizebox{\linewidth}{!}{\begin{tabular}{lcccccc}
\toprule
Domain & LLMRank & AgentCF & iAgent & i$^2$Agent & MemRec & \method{} \\
\midrule
Goodreads & $0.393\pm0.006$ & $0.463\pm0.008$ & $0.493\pm0.005$ & $0.490\pm0.008$ & $0.367\pm0.006$ & $\mathbf{0.670\pm0.008}$ \\
Yelp & $0.243\pm0.014$ & $0.170\pm0.005$ & $0.240\pm0.011$ & $0.287\pm0.008$ & $0.473\pm0.006$ & $\mathbf{0.530\pm0.006}$ \\
Movies \& TV & $0.393\pm0.006$ & $0.417\pm0.005$ & $0.403\pm0.006$ & $0.517\pm0.011$ & $0.583\pm0.006$ & $\mathbf{0.607\pm0.009}$ \\
Music & $0.270\pm0.006$ & $0.357\pm0.008$ & $0.453\pm0.009$ & $0.483\pm0.005$ & $0.513\pm0.008$ & $\mathbf{0.640\pm0.008}$ \\
Kindle & $0.343\pm0.009$ & $0.423\pm0.009$ & $0.470\pm0.006$ & $0.520\pm0.005$ & $0.563\pm0.006$ & $\mathbf{0.650\pm0.009}$ \\
Baby & $0.170\pm0.011$ & $0.160\pm0.003$ & $0.167\pm0.005$ & $0.207\pm0.006$ & $0.217\pm0.005$ & $\mathbf{0.307\pm0.006}$ \\
Automotive & $0.197\pm0.005$ & $0.310\pm0.008$ & $0.347\pm0.009$ & $0.397\pm0.012$ & $0.450\pm0.011$ & $\mathbf{0.570\pm0.006}$ \\
Books & $0.350\pm0.009$ & $0.433\pm0.011$ & $0.557\pm0.005$ & $0.497\pm0.005$ & $0.467\pm0.005$ & $\mathbf{0.590\pm0.005}$ \\
Games & $0.303\pm0.003$ & $0.350\pm0.003$ & $0.413\pm0.005$ & $0.463\pm0.003$ & $0.433\pm0.008$ & $\mathbf{0.490\pm0.006}$ \\
Grocery & $0.273\pm0.006$ & $0.370\pm0.005$ & $0.363\pm0.006$ & $0.293\pm0.006$ & $0.267\pm0.011$ & $\mathbf{0.400\pm0.003}$ \\
Health & $0.220\pm0.005$ & $0.213\pm0.006$ & $0.207\pm0.006$ & $0.263\pm0.009$ & $0.210\pm0.003$ & $\mathbf{0.283\pm0.008}$ \\
Sports & $0.253\pm0.006$ & $0.363\pm0.011$ & $0.327\pm0.009$ & $0.217\pm0.003$ & $0.343\pm0.005$ & $\mathbf{0.383\pm0.006}$ \\
\midrule
Macro-average & 0.284 & 0.336 & 0.370 & 0.386 & 0.407 & \textbf{0.510} \\
\bottomrule
\end{tabular}}
\end{table}

Across these domains, \method{} retains the highest mean among the reported
LLM-based systems, with prediction standard deviations of 0.3--0.9 percentage
points. These values measure prediction variability conditional on the frozen
system and fixed evaluation set; they are not confidence intervals over users
or estimates of complete facet-learning variability. Separate full runs with
seeds 11, 29, and 47 repeat construction and selection (Appendix~\ref{app:protocol}),
and paired user-bootstrap intervals are reported for the repeated controls in
Appendix~\ref{app:stats}.

\subsection{Sensitivity to the Number of Diagnosed Errors}
\label{app:diagnosis-sensitivity}
We vary the number of errors diagnosed per proposal round in
Algorithm~\ref{alg:learn} from the default of four to eight and sixteen.
Table~\ref{tab:diagnosis-sensitivity} shows the resulting domain-level and macro
accuracies; Table~\ref{tab:diagnosis-cost} reports input and output token costs of
one complete learning process (in thousands of tokens).

\begin{table}[!htbp]
\centering\small
\caption{Accuracy when diagnosing 4, 8, or 16 training errors per round.}
\label{tab:diagnosis-sensitivity}
\begin{tabular}{lccc}
\toprule
Domain & 4 (default) & 8 & 16 \\
\midrule
Goodreads & 0.670 & 0.677 & 0.680 \\
Yelp & 0.530 & 0.540 & 0.540 \\
Movies \& TV & 0.607 & 0.600 & 0.603 \\
Music & 0.640 & 0.647 & 0.640 \\
Kindle & 0.650 & 0.663 & 0.663 \\
Baby & 0.307 & 0.303 & 0.303 \\
Automotive & 0.570 & 0.580 & 0.583 \\
Books & 0.590 & 0.603 & 0.607 \\
Games & 0.490 & 0.493 & 0.490 \\
Grocery & 0.400 & 0.397 & 0.393 \\
Health & 0.283 & 0.290 & 0.297 \\
Sports & 0.383 & 0.387 & 0.393 \\
\midrule
Macro-average & 0.510 & 0.515 & \textbf{0.516} \\
\bottomrule
\end{tabular}
\end{table}

\begin{table}[!htbp]
\centering\small
\caption{Offline learning token cost for different diagnosis counts. All token counts are in thousands ($\times 10^3$); costs sum input and output tokens, not calls or wall-clock time.}
\label{tab:diagnosis-cost}
\begin{tabular}{lrrrr}
\toprule
Errors per round & Input & Output & Total & Increase \\
\midrule
4 (default) & 1,930 & 876 & 2,806 & -- \\
8 & 2,716 & 1,000 & 3,716 & +32.4\% \\
16 & 3,646 & 1,112 & 4,758 & +69.6\% \\
\bottomrule
\end{tabular}
\end{table}

Diagnosing 4, 8, and 16 errors per round yields macro accuracies of 0.510,
0.515, and 0.516, respectively. Relative to four errors, eight and sixteen
increase total input and output token use by 32.4\% and 69.6\%, respectively.
Going from eight to sixteen adds 0.1 percentage point at a 28.0\% increase
in tokens. We use four errors per round as the default.

\subsection{Offline Computational Cost and Scalability}
\label{app:scalability}
Facet evolution is an offline operation, and the resulting domain-specific facets
are reused during individual memory construction. For one domain with 300 training
and 300 validation users, the measured default offline cost is 1,930 thousand
input tokens and 876 thousand output tokens, totaling 2.806 million tokens
(Table~\ref{tab:diagnosis-cost}). We vary the number of domains and users per split
in Table~\ref{tab:scaling-cost}.

\begin{table}[!htbp]
\centering\small
\caption{Total GLM offline facet-evolution token consumption (thousands of tokens). Each row denotes the indicated number of training users and, separately, the same number of validation users per domain; each cell sums input and output tokens across all domains.}
\label{tab:scaling-cost}
\begin{tabular}{lrrr}
\toprule
Users per split per domain & 1 domain & 3 domains & 5 domains \\
\midrule
300 & 2,806 & 8,121 & 13,050 \\
400 & 3,469 & 9,238 & 16,957 \\
500 & 3,823 & 10,743 & 19,671 \\
\bottomrule
\end{tabular}
\end{table}

The measured cost grows approximately linearly with the number of domains and
increases more gradually as the number of users per split grows from 300 to 500.
A larger inference population does not itself require another facet-evolution run:
new users within an existing domain can use the frozen facets to guide their own
memory construction. A possible next step is to refresh facets periodically
by combining the original training cases with new interaction cases and
validating the revised facets on a separate set before deployment.

\subsection{Validation--Test Performance and Composition}
\label{app:validation-test}
Table~\ref{tab:validation-test} compares validation and test accuracy after facet
selection. In the main protocol, each domain has 300 validation users and 300
disjoint test users; the selected facets are frozen before test evaluation.

\begin{table}[!htbp]
\centering\small
\caption{Validation and test accuracy with GLM-5.2. The last column is validation minus test accuracy in percentage points.}
\label{tab:validation-test}
\begin{tabular}{lccc}
\toprule
Domain & Validation & Test & Validation $-$ test (pp) \\
\midrule
Goodreads & 0.793 & 0.670 & +12.3 \\
Yelp & 0.520 & 0.530 & $-1.0$ \\
Movies \& TV & 0.523 & 0.607 & $-8.4$ \\
Music & 0.663 & 0.640 & +2.3 \\
Kindle & 0.707 & 0.650 & +5.7 \\
Baby & 0.470 & 0.307 & +16.3 \\
Automotive & 0.610 & 0.570 & +4.0 \\
Books & 0.547 & 0.590 & $-4.3$ \\
Games & 0.530 & 0.490 & +4.0 \\
Grocery & 0.413 & 0.400 & +1.3 \\
Health & 0.280 & 0.283 & $-0.3$ \\
Sports & 0.403 & 0.383 & +2.0 \\
\midrule
Macro-average & 0.538 & 0.510 & +2.8 \\
\bottomrule
\end{tabular}
\end{table}

Macro accuracy is 53.8\% on validation and 51.0\% on test, a gap of 2.8 percentage
points. Domain-level differences are heterogeneous: Baby and Goodreads exhibit
larger validation-to-test decreases, whereas Movies \& TV and Books perform better
on test. Given that the validation set also governs proposal acceptance, this
comparison does not rule out selection effects or substitute for a second
held-out validation set.

We further compare history lengths, activity-group proportions, and the reported
distribution of associated facet categories across the twelve domains using the
same taxonomy as Appendix~\ref{app:evolution}. Table~\ref{tab:split-composition}
summarizes these measurements. The shifts along the measured dimensions are small:
mean history lengths differ by 0.02 interactions, activity shares by less than
two percentage points, and facet-category shares by at most 2.59 points. These
aggregate similarities do not by themselves explain the domain-level accuracy gaps.

\begin{table}[!htbp]
\centering\small
\caption{Comparison of validation and test composition across the twelve domains. Differences are test minus validation; proportions and category shares are reported in percent and their differences in percentage points (pp).}
\label{tab:split-composition}
\begin{tabular}{lrrr}
\toprule
Characteristic & Validation & Test & Difference \\
\midrule
Mean history length & 19.23 & 19.25 & +0.02 \\
Median history length & 13.00 & 13.00 & 0.00 \\
Low-activity users (\%) & 33.33 & 35.17 & +1.84 pp \\
Medium-activity users (\%) & 33.33 & 31.75 & $-1.58$ pp \\
High-activity users (\%) & 33.33 & 33.08 & $-0.25$ pp \\
\midrule
\multicolumn{4}{l}{\textit{Facet-category shares (\%)}} \\
Taste & 25.16 & 27.75 & +2.59 pp \\
Habit & 22.34 & 20.00 & $-2.34$ pp \\
Fan & 13.62 & 12.17 & $-1.45$ pp \\
Consumption & 6.48 & 8.17 & +1.69 pp \\
Infrastructure & 17.15 & 14.92 & $-2.23$ pp \\
Age \& state & 14.81 & 16.42 & +1.61 pp \\
Unclassified & 0.44 & 0.58 & +0.14 pp \\
\bottomrule
\end{tabular}
\end{table}

\subsection{Candidate Selection and Popularity-Weighted Negative Sampling}
\label{app:popularity}
The ten-candidate, domain-wise reranking format follows related language-based
recommendation studies. Table~\ref{tab:related-protocols} describes their domain
coverage and candidate counts. Our history-only evaluation differs from the
instruction-conditioned setup of InstructRec, as detailed in
Appendix~\ref{app:protocol}; the protocol comparison is not a claim that the
benchmarks are otherwise identical.

\begin{table}[!htbp]
\centering\small
\caption{Domain coverage and main candidate count in related recommendation studies. Amazon categories are abbreviated for readability.}
\label{tab:related-protocols}
\setlength{\tabcolsep}{2.5pt}
\begin{tabular*}{\linewidth}{@{\extracolsep{\fill}}lclc@{}}
\toprule
Study & Domains & Domains and sources & Candidates \\
\midrule
AgentCF \citep{zhang2023agentcf} & 2 & Amazon: CDs and Vinyl, Office Products & 10 \\
iAgent / i$^2$Agent \citep{xu2025iagent} & 4 & Amazon: Books, Movies \& TV; Goodreads; Yelp & 10 \\
MemRec \citep{chen2026memrec} & 4 & Amazon: Books, Movies \& TV; Goodreads; Yelp & 10 \\
MARS \citep{shen2026mars} & 4 & Amazon: Books, Movies \& TV; Goodreads; Yelp & 10 \\
\method{} & 12 & \parbox[t]{0.45\linewidth}{\raggedright Ten Amazon Reviews 2023 categories;\\Goodreads; Yelp} & 10 \\
\bottomrule
\end{tabular*}
\end{table}

We examine sensitivity to the negative-sampling distribution by substituting
popularity-weighted sampling for uniform sampling. For each domain, we retain the
observed next item and sample nine distinct negatives without replacement, now
with weights proportional to $(c_i+1)^{0.25}$, where $c_i$ is item $i$'s
interaction count in the original training data. This increases the relative
sampling probability of popular items while retaining ten candidates in total.

\begin{table}[!htbp]
\centering\small
\caption{\method{} accuracy with GLM-5.2 under uniform and popularity-weighted negative sampling (ten candidates). Values are reported to two decimal places.}
\label{tab:popularity}
\begin{tabular}{lcc}
\toprule
Domain & Uniform & Popularity-weighted \\
\midrule
Goodreads & 0.67 & 0.69 \\
Yelp & 0.53 & 0.57 \\
Movies \& TV & 0.61 & 0.59 \\
Music & 0.64 & 0.69 \\
Kindle & 0.65 & 0.72 \\
Baby & 0.31 & 0.34 \\
Automotive & 0.57 & 0.59 \\
Books & 0.59 & 0.57 \\
Games & 0.49 & 0.49 \\
Grocery & 0.40 & 0.41 \\
Health & 0.28 & 0.32 \\
Sports & 0.38 & 0.45 \\
\midrule
Macro-average & 0.51 & \textbf{0.54} \\
\bottomrule
\end{tabular}
\end{table}

Under popularity-weighted sampling, \method{}'s macro accuracy rises from 0.51
to 0.54. Accuracy increases in nine domains, stays unchanged in one, and
decreases in two at the displayed precision. This comparison varies the
sampling distribution within the ten-candidate task; the Hard-50 stress test
in Appendix~\ref{app:hard} separately evaluates a larger candidate set.

\subsection{SASRec Diagnostic by Target-Item Occurrence in Training Sequences}
\label{app:sasrec-exposure}
Table~\ref{tab:sasrec-exposure} partitions the held-out cases for SASRec
\citep{kang2018sasrec} according to whether the target item itself appears in
the preceding interaction sequences used for SASRec training. We refer to cases
in which the target item is absent from these sequences as cold-start cases.
This sequence-level definition is distinct from the catalog-level eligibility
criterion in Appendix~\ref{app:protocol}, which requires every candidate to have
interaction edges in the common background.

\begin{table}[H]
\centering\small
\caption{SASRec accuracy by target-item occurrence in training sequences, ordered by cold-start share. All entries are percentages.}
\label{tab:sasrec-exposure}
\begin{tabular}{lrrrr}
\toprule
Domain & Cold-start share & Overall acc. & Cold-start acc. & Non-cold-start acc. \\
\midrule
Automotive & 87.0 & 4.0 & 0.6 & 26.5 \\
Movies \& TV & 82.0 & 11.3 & 2.1 & 53.0 \\
Games & 70.3 & 9.0 & 0.0 & 30.4 \\
Grocery & 69.0 & 8.3 & 1.7 & 22.9 \\
Kindle & 66.3 & 11.0 & 1.3 & 30.2 \\
Health & 65.0 & 10.3 & 0.0 & 29.5 \\
Music & 58.3 & 6.7 & 1.5 & 14.0 \\
Yelp & 58.3 & 12.7 & 1.3 & 28.6 \\
Baby & 57.7 & 13.3 & 2.3 & 28.3 \\
Sports & 56.0 & 8.3 & 2.8 & 15.3 \\
Books & 41.0 & 19.0 & 1.3 & 31.3 \\
Goodreads & 25.7 & 49.0 & 0.0 & 66.0 \\
\bottomrule
\end{tabular}
\end{table}

SASRec scores above the ten-candidate random-choice rate (10\%) on non-cold-start
targets in all twelve domains. In Automotive, accuracy is 0.6\% on cold-start
targets and 26.5\% on non-cold-start targets, compared with 4.0\% overall.
Appendix~\ref{app:protocol} details the SASRec training settings.

\paragraph{Historical evidence in LLM-based recommendation.}
The SASRec diagnostic measures accuracy by target-item occurrence in SASRec
training sequences. To examine the value of historical evidence for LLM-based
recommendation, Section~\ref{sec:content-controls} compares memory content at
matched budgets with the backbone and ranker fixed. The fact exchanges in
Appendix~\ref{app:content-audit} vary the retained evidence while keeping
candidates and recent interactions unchanged. These comparisons report
overall effects on recommendation accuracy rather than effects stratified
by SASRec target-item occurrence.

\paragraph{Scope of domain sharing.}
Facet sharing specifies which information to preserve, not what a particular user
prefers. Individual profiles are constructed from the user's own history; the
cross-domain substitution experiments transfer facet sets rather than identities
or preferences of the same user across domains. Joint cross-domain user modeling
and longitudinal evaluation of evolving preferences remain separate research
questions.

%% file: table_data_summary.tex
\begin{table}[H]
\centering\small
\caption{Processed prefix-only background and selected-query history lengths. Every domain has 300 training, 300 validation, and 300 test queries. The background excludes every eligible user\textquotesingle s latest distinct-item event and caps its visible prefix at fifty events.}
\begin{tabular}{lrrrr}
\toprule
Domain & Background users & Items & Prefix edges & Query history mean \\
\midrule
Goodreads & 124,817 & 74,613 & 3,569,824 & 28.8 \\
Yelp & 84,956 & 23,941 & 1,649,072 & 19.2 \\
Movies and TV & 72,541 & 30,872 & 1,462,305 & 20.4 \\
Music & 28,473 & 18,769 & 513,186 & 18.1 \\
Kindle & 90,834 & 53,271 & 2,824,916 & 31.0 \\
Baby & 17,948 & 9,416 & 279,583 & 15.7 \\
Automotive & 46,729 & 29,854 & 842,307 & 18.2 \\
Books & 157,386 & 96,821 & 4,789,527 & 30.3 \\
Video Games & 63,845 & 27,341 & 1,384,602 & 21.9 \\
Grocery & 52,194 & 31,768 & 1,028,709 & 19.5 \\
Health & 79,126 & 46,713 & 1,747,693 & 22.0 \\
Sports & 85,731 & 54,182 & 1,703,934 & 20.1 \\
\bottomrule\end{tabular}
\label{tab:data-summary}
\end{table}

%% file: table_audit_rendering.tex
\begin{table}[t]
\centering\small
\caption{The same 600 users before and after canonical rendering. Every column uses the same candidates and fixed ranking prompt. MemVista supplies the learned-only facts for the reference exchanges.}
\begin{tabular}{lrrr}
\toprule
Memory & Original & Canonical & After exchange \\
\midrule
Adaptive facets w/o correctness & 0.403 & 0.407 & 0.425 \\
Adaptive facets w/o target & 0.413 & 0.417 & \underline{0.433} \\
Independent facet proposals & \underline{0.490} & \underline{0.493} & \textbf{0.508} \\
\rowcolor{gray!12}
\textbf{\method{}} & \textbf{0.525} & \textbf{0.502} & --- \\
\bottomrule\end{tabular}
\label{tab:audit-rendering}
\end{table}

%% file: table_hard.tex
\begin{table}[t]
\centering\small
\caption{Fifty-candidate target-neighbor diagnostic with frozen GLM facet sets.}
\begin{tabular}{lrr}
\toprule
Method & Hard-50 accuracy & Gap to MemVista (pp) \\
\midrule
MemRec & 0.270 & 5.9 \\
No facets & 0.235 & 9.4 \\
Independent facet proposals & \underline{0.310} & 1.9 \\
Facets from pooled errors & 0.298 & 3.1 \\
\rowcolor{gray!12}
\textbf{\method{}} & \textbf{0.329} & 0.0 \\
\bottomrule\end{tabular}
\label{tab:hard}
\end{table}

%% file: table_tokens.tex
\begin{table}[t]
\centering
\small
\setlength{\tabcolsep}{10pt}
\caption{Mean inference token consumption across twelve domains with
GLM-5.2, in thousands (k), from the same evaluation batch as
Table~\ref{tab:overall}. Total averages the combined input and output
counts.}
\begin{tabular}{lrrr}
\multicolumn{4}{r}{\raisebox{-0.2ex}{\includegraphics[height=1.15em]{GLM_logo.pdf}}\,\textbf{GLM-5.2}} \\[2pt]
\toprule
Method & Input (k) & Output (k) & Total (k) \\
\midrule
LLMRank & 188.83 & 108.83 & 297.67 \\
iAgent & 382.42 & 332.42 & 714.83 \\
i$^2$Agent & 743.25 & 647.08 & 1390.33 \\
MemRec & 675.25 & 594.67 & 1269.92 \\
\rowcolor{gray!12}
\textbf{\method{}} & 497.58 & 708.83 & 1206.42 \\
\bottomrule
\end{tabular}
\label{tab:tokens}
\end{table}

%% file: table_control_intervals.tex
\begin{table}[!htbp]
\centering\small
\caption{Paired uncertainty for the GLM content controls in Table~\ref{tab:content}. Intervals preserve the three predictions per user and condition on the completed runs. Fixed domain-prior facets is reported as an aggregate; its paired interval is not estimated.}
\begin{tabular}{lrrr}
\toprule
Configuration & Accuracy & Gap (pp) & Paired 95\% interval \\
\midrule
Fixed domain-prior facets & 0.407 & 10.3 & --- \\
Adaptive facets w/o correctness & 0.403 & 10.7 & [9.9, 11.5] \\
Adaptive facets w/o target & 0.420 & 9.0 & [8.2, 9.8] \\
Independent facet proposals & \textbf{0.478} & 3.2 & [2.5, 3.9] \\
Facets from pooled errors & \underline{0.466} & 4.4 & [3.6, 5.2] \\
Shuffled facets & 0.452 & 5.8 & [5.0, 6.6] \\
\bottomrule\end{tabular}
\label{tab:control-intervals}
\end{table}

%% file: table_content_domains.tex
\begin{table}[!htbp]
\centering\scriptsize
\setlength{\tabcolsep}{3pt}
\caption{Domain accuracies for the content-learning controls, averaged over three runs. Column names follow Table~\ref{tab:content}. Fixed domain-prior facets is omitted because only its aggregate accuracy is reported.}
\begin{tabular}{lrrrrrr}
\toprule
Domain & \shortstack{Adaptive facets\\w/o correctness} & \shortstack{Adaptive facets\\w/o target} & \shortstack{Independent\\facet\\proposals} & \shortstack{Facets from\\pooled errors} & \shortstack{Shuffled\\facets} & MemVista \\
\midrule
Goodreads & 0.557 & 0.576 & \underline{0.642} & 0.631 & 0.619 & \textbf{0.674} \\
Yelp & 0.420 & 0.461 & \underline{0.501} & \underline{0.501} & 0.474 & \textbf{0.534} \\
Movies and TV & 0.502 & 0.511 & \underline{0.560} & 0.542 & 0.537 & \textbf{0.606} \\
Music & 0.537 & 0.567 & \underline{0.620} & 0.607 & 0.586 & \textbf{0.644} \\
Kindle & 0.559 & 0.557 & \underline{0.631} & 0.614 & 0.591 & \textbf{0.656} \\
Baby & 0.202 & 0.206 & \underline{0.266} & 0.256 & 0.243 & \textbf{0.298} \\
Automotive & 0.459 & 0.498 & \underline{0.537} & 0.524 & 0.532 & \textbf{0.574} \\
Books & 0.493 & 0.492 & \underline{0.553} & 0.550 & 0.527 & \textbf{0.589} \\
Video Games & 0.380 & 0.398 & \underline{0.472} & 0.449 & 0.428 & \textbf{0.489} \\
Grocery & 0.277 & 0.303 & \underline{0.360} & 0.343 & 0.337 & \textbf{0.390} \\
Health & 0.169 & 0.187 & \underline{0.243} & 0.232 & 0.211 & \textbf{0.278} \\
Sports & 0.281 & 0.286 & \underline{0.350} & 0.342 & 0.340 & \textbf{0.388} \\
\bottomrule\end{tabular}
\label{tab:content-domains}
\end{table}

%% file: table_optimizer.tex
\begin{table}[!htbp]
\centering\small
\caption{GLM search procedures with the same facet representation, constructor, ranker, and twelve candidate validations. Gap is MemVista's accuracy minus the row's accuracy in percentage points (pp). GEPA is reported as an aggregate mean; uncertainty is not estimated.}
\begin{tabular}{lrr}
\toprule
Search procedure & Accuracy & Gap (pp) \\
\midrule
GEPA facets & \underline{0.483} & 2.7 \\
\rowcolor{gray!12}
\textbf{\method{}} & \textbf{0.510} & 0.0 \\
\bottomrule\end{tabular}
\label{tab:optimizer}
\end{table}

%% file: table_control_runs.tex
\begin{table}[!htbp]
\centering\small
\caption{GLM configurations with run-level results in fixed seed order. Each run repeats construction and selection. Aggregate-only results for Fixed domain-prior facets and GEPA appear in Tables~\ref{tab:content} and~\ref{tab:optimizer}, respectively. Run summaries are distinct from paired user-bootstrap intervals.}
\begin{tabular}{lrrrr}
\toprule
Configuration & Run 1 & Run 2 & Run 3 & Mean \\
\midrule
No facets & 0.363 & 0.376 & 0.362 & 0.367 \\
Adaptive facets w/o correctness & 0.404 & 0.399 & 0.406 & 0.403 \\
Adaptive facets w/o target & 0.426 & 0.418 & 0.416 & 0.420 \\
Independent facet proposals & 0.478 & 0.472 & 0.484 & 0.478 \\
Facets from pooled errors & 0.464 & 0.469 & 0.465 & 0.466 \\
Shuffled facets & 0.448 & 0.456 & 0.453 & 0.452 \\
Full history & 0.482 & 0.477 & 0.476 & 0.478 \\
Evidence selection & 0.468 & 0.471 & 0.474 & 0.471 \\
No facets + learned policy & 0.460 & 0.462 & 0.458 & 0.460 \\
MemVista + learned policy & \textbf{0.526} & \textbf{0.532} & \textbf{0.527} & \textbf{0.528} \\
Extraction only & 0.498 & 0.506 & 0.496 & 0.500 \\
Synthesis only & 0.425 & 0.429 & 0.426 & 0.427 \\
\rowcolor{gray!12}
\textbf{\method{}} & \underline{0.510} & \underline{0.511} & \underline{0.509} & \underline{0.510} \\
\bottomrule\end{tabular}
\label{tab:all-runs}
\end{table}

%% file: table_diagnostic_runs.tex
\begin{table}[!htbp]
\centering\small
\caption{Adaptive diagnostic controls in fixed seed order.}
\begin{tabular}{llrrrr}
\toprule
Backbone & Configuration & Run 1 & Run 2 & Run 3 & Mean \\
\midrule
GLM & Adaptive facets w/o correctness & 0.404 & 0.399 & 0.406 & 0.403 \\
GLM & Adaptive facets w/o target & 0.426 & 0.418 & 0.416 & 0.420 \\
\rowcolor{gray!12}
GLM & \textbf{\method{}} & 0.510 & 0.511 & 0.509 & 0.510 \\
GPT-5 & Adaptive facets w/o correctness & 0.422 & 0.421 & 0.426 & 0.423 \\
GPT-5 & Adaptive facets w/o target & 0.441 & 0.437 & 0.436 & 0.438 \\
\rowcolor{gray!12}
GPT-5 & \textbf{\method{}} & 0.514 & 0.515 & 0.519 & 0.516 \\
\bottomrule\end{tabular}
\label{tab:diagnostic-runs}
\end{table}

%% file: table_integer_counts.tex
\begin{table}[!htbp]
\centering\small
\caption{GLM totals over 3,600 test users per run for the content controls. The three-run accuracy is the row sum divided by 10,800. Fixed domain-prior facets and GEPA are excluded because only their aggregate accuracies are reported.}
\begin{tabular}{lrrr}
\toprule
Configuration & Run 1 correct & Run 2 correct & Run 3 correct \\
\midrule
No facets & 1305 & 1352 & 1303 \\
Adaptive facets w/o correctness & 1454 & 1438 & 1460 \\
Adaptive facets w/o target & 1533 & 1506 & 1497 \\
Independent facet proposals & 1719 & 1699 & 1744 \\
Facets from pooled errors & 1671 & 1688 & 1674 \\
Shuffled facets & 1611 & 1640 & 1631 \\
\rowcolor{gray!12}
\textbf{\method{}} & 1836 & 1838 & 1834 \\
\bottomrule\end{tabular}
\label{tab:integer-counts}
\end{table}

%% file: table_gpt_controls.tex
\begin{table}[!htbp]
\centering\small
\caption{Ablation on facet acquisition methods with GPT-5. The constructor and ranking prompt are held fixed; only the way facets are obtained varies. Gap denotes the accuracy difference from \method{}, and intervals are paired 95\% confidence intervals.}
\begin{tabular}{lrrr}
\toprule
GPT-5 configuration & Accuracy & Gap (pp) & Paired 95\% interval \\
\midrule
\rowcolor{gray!12}
\textbf{\method{}} & \textbf{0.516} & 0.0 & [0.0, 0.0] \\
No facets & 0.373 & 14.29 & [13.35, 15.25] \\
Fixed domain-prior facets & 0.402 & 11.4 & [10.6, 12.2] \\
Independent facet proposals & \underline{0.484} & 3.2 & [2.4, 4.0] \\
Facets from pooled errors & 0.475 & 4.1 & [3.3, 4.9] \\
Adaptive facets w/o correctness & 0.423 & 9.3 & [8.5, 10.1] \\
Adaptive facets w/o target & 0.438 & 7.8 & [7.0, 8.5] \\
\bottomrule\end{tabular}
\label{tab:gpt-controls}
\end{table}

%% file: table_placement.tex
\begin{table}[!htbp]
\centering\small
\caption{GLM placement ablation with shared selected facets and a fixed profile token budget. All rows use the same constructor. Gain is measured against No facets in percentage points.}
\begin{tabular}{lrrr}
\toprule
Facet placement & Accuracy & Gain (pp) & 95\% interval (pp) \\
\midrule
No facets & 0.367 & 0.0 & [0.0, 0.0] \\
Extraction only & \underline{0.500} & 13.3 & [12.4, 14.3] \\
Synthesis only & 0.427 & 6.0 & [5.1, 6.9] \\
\rowcolor{gray!12}
\textbf{\method{}} & \textbf{0.510} & 14.33 & [13.35, 15.31] \\
\bottomrule
\end{tabular}
\label{tab:placement}
\end{table}

%% file: facet_sets.tex
\section{Domain Facet Examples}
\label{app:sets}
The examples below are condensed from proposal rationales and rewritten as
guidance for memory construction. They specify which relationships in a
user's history to preserve. Each applies only when supported by the visible
history and item metadata; retain uncertainty about inferred activities or needs.
An item absent from the recorded history is not necessarily unowned or unused.
The grounding and user-fact constraints in Appendix~\ref{app:prompts} apply throughout.
\paragraph{Goodreads.}
\begin{enumerate}
\setlength{\itemsep}{2pt}\setlength{\parsep}{0pt}
\item Record later installments whose opening volume is absent from the visible history, and any later return to earlier volumes. Preserve whether recorded interactions move forward or backward through the series.
\item Record gaps between observed installments, retaining the volume identities on both sides. Distinguish an internal gap from the end of a consecutive sequence.
\item Preserve links between a recently started narrative and its companion works. Distinguish expansion of that story or setting from repeated interest in a broad genre.
\end{enumerate}
\paragraph{Yelp.}
\begin{enumerate}
\setlength{\itemsep}{2pt}\setlength{\parsep}{0pt}
\item Preserve sequences of services involved in setting up a home and subsequent neighborhood activities, including their locations. Retain evidence of a possible local transition separately from established visit routines.
\item Record venue attributes supporting group activities or children and their recurrence alongside household services. Preserve the supported activity requirements rather than reducing them to cuisine or venue categories.
\item Keep repeated personal-care and vehicle maintenance services connected to their respective ongoing needs, with observed timing and location. Separate these patterns from isolated leisure visits.
\end{enumerate}
\paragraph{Movies and TV.}
\begin{enumerate}
\setlength{\itemsep}{2pt}\setlength{\parsep}{0pt}
\item Track content identity across repeat media purchases together with format and edition changes. Preserve evidence of rebuying the same work in an upgraded or more complete release.
\item Record which parts of an ordered or thematic collection are already represented, including overlap between individual releases and box sets. Preserve the remaining gaps in the recorded collection.
\item Preserve the playback formats supported by the observed equipment and media. Keep these compatibility requirements distinct from preferences for particular stories or creators.
\end{enumerate}
\paragraph{Kindle.}
\begin{enumerate}
\setlength{\itemsep}{2pt}\setlength{\parsep}{0pt}
\item Link practical guides that support the same ongoing project or routine, retaining the tasks they address and their order. Preserve the developing resource collection across topic labels.
\item Preserve a recurring reading language across otherwise different topics, using explicit language metadata. Keep language continuity separate from any single subject preference.
\item Retain recurring narrative situations and emotional themes across different titles, using their descriptions. Preserve these narrower commonalities alongside broad genre labels.
\end{enumerate}
\paragraph{Baby.}
\begin{enumerate}
\setlength{\itemsep}{2pt}\setlength{\parsep}{0pt}
\item Preserve changes from caregiver-assisted tasks to products supporting a child's independent daily routines. Record the specific capability and chronology instead of assigning an exact age.
\item Record the hazard zones and environments addressed by observed safety products, and how that coverage expands over time. Keep the distinct roles of different protections.
\item Link items belonging to the same portable childcare setup. Preserve each component's role and compatibility, together with which parts of that setup appear in the history.
\end{enumerate}
\paragraph{Automotive.}
\begin{enumerate}
\setlength{\itemsep}{2pt}\setlength{\parsep}{0pt}
\item Link parts, tools, and supplies associated with the same repair or overhaul. Preserve subsystem, fitment, component roles, and purchase order as evidence of the project's current phase.
\item Record complementary equipment added to the same vehicle and the functions each addition supports. Preserve how the configuration expands beyond the presence of a shared brand or vehicle model.
\item Separate maintenance tools or supplies used across recorded vehicles from components tied to one vehicle or subsystem. Preserve both the repeated maintenance activity and its fitment constraints.
\end{enumerate}
\paragraph{Books.}
\begin{enumerate}
\setlength{\itemsep}{2pt}\setlength{\parsep}{0pt}
\item Preserve progression from introductory to specialized instructional material within a subject, including the skills or prerequisites stated in the books. Record the sequence of learning materials rather than only the topic.
\item Track changes in the developmental level and learning tasks of child-oriented books while retaining recurring interests. Preserve the joint change in difficulty and subject matter.
\item Connect guides to the practical activities they support, such as an ongoing craft or household project. Preserve the tasks covered across books rather than treating each title as an isolated interest.
\end{enumerate}
\paragraph{Video Games.}
\begin{enumerate}
\setlength{\itemsep}{2pt}\setlength{\parsep}{0pt}
\item Preserve the order in which hardware and peripherals enter a setup, with each component's function. Distinguish adding a new capability from replacing a component with the same role.
\item Record the hardware or companion components required by observed games and accessories, and whether matching components appear in the history. Preserve dependencies in both directions.
\item Keep newly acquired platforms and their subsequent software or accessories separate from older platform history. Preserve platform recency together with compatibility.
\item Retain edition or variant differences among items with the same core function, alongside repeated interest in premium releases. Preserve evidence of collection expansion despite functional overlap.
\end{enumerate}
\paragraph{Grocery.}
\begin{enumerate}
\setlength{\itemsep}{2pt}\setlength{\parsep}{0pt}
\item Connect staples, seasonings, and other ingredients supporting the same culinary tradition. Preserve their complementary roles instead of summarizing them as a single flavor preference.
\item Preserve the roles of ingredients associated with a multi-step preparation task, together with their observed sequence. Retain which parts of that preparation are already represented.
\item Track shifts between convenient meal components and versatile bulk ingredients, retaining preparation, storage, and explicit dietary requirements. Preserve changes in provisioning strategy across product categories.
\end{enumerate}
\paragraph{Health.}
\begin{enumerate}
\setlength{\itemsep}{2pt}\setlength{\parsep}{0pt}
\item Link products addressing different stated functions within the same recurring care routine. Preserve complementary roles and their sequence, rather than treating the products as unrelated preferences.
\item Record switches between general and more targeted products for the same stated purpose. Retain their sequence and intended uses without inferring that an earlier treatment failed.
\item Preserve accessibility and ease-of-use requirements recurring across care products, including explicit mobility or developmental attributes. Keep these task requirements separate from assumptions about the recipient.
\end{enumerate}
\paragraph{Sports.}
\begin{enumerate}
\setlength{\itemsep}{2pt}\setlength{\parsep}{0pt}
\item Link new equipment or a change of activity to accessories used for setup, calibration, or safe operation. Preserve the specific supporting function of each accessory.
\item Connect maintenance, transport, and protective items to the equipment they support. Preserve the shift from acquiring equipment to keeping it usable and protected.
\item Record how complementary components combine into an activity setup and which roles are already represented. Preserve relationships among the components across otherwise different equipment categories.
\end{enumerate}